\documentclass[twocolumn]{aastex701}
\usepackage{CJKutf8}
\usepackage{chemformula}
\usepackage{gensymb}

\graphicspath{{./}{figures/}}
\begin{document}
\begin{CJK*}{UTF8}{gbsn}

\title{Atmospheric Escape and Replenishment in Planetary Systems\footnote{A workshop held at the Space Telescope Science Institute on November 4-7, 2025.}: \\The State of the Art in Theory and Observations}

\author[0000-0002-2248-3838]{Leonardo A. Dos Santos}
\affiliation{Space Telescope Science Institute, Baltimore, MD, USA}
\email{ldsantos@stsci.edu}

\author[0000-0003-3667-8633]{Joshua D. Lothringer}
\affiliation{Space Telescope Science Institute, Baltimore, MD, USA}
\email{jlothringer@stsci.edu}

% Tier 1 co-authors start here
\author[0000-0003-4157-832X]{Munazza K. Alam}
\affiliation{Space Telescope Science Institute, Baltimore, MD, USA}
\email{malam@stsci.edu}

\author[orcid=0000-0002-9030-0132]{Katherine A. Bennett}
\affiliation{Department of Earth \& Planetary Sciences, Johns Hopkins University, Baltimore, MD, USA}
\email{kbenne50@jhu.edu}

\author[0000-0002-7520-5663,sname='Broome']{Madelyn I. Broome}
\affiliation{University of California Santa Cruz, Santa Cruz, CA, USA}
\affiliation{Space Telescope Science Institute, Baltimore, MD, USA}
\email{mabroome@ucsc.edu}

\author[0009-0008-8739-0932]{Richard D. Chatterjee}
\affiliation{School of Physics and Astronomy, University of Leeds, UK}
\email{R.D.Chatterjee@leeds.ac.uk}

\author[0009-0005-1342-0455]{Yixuan Chen(陈逸轩)}
\affiliation{Imperial Astrophysics, Department of Physics, Blackett Laboratory, Imperial College London, London, UK}
\email{yc6919@ic.ac.uk}

\author[0000-0002-4260-385X]{Yi Duann}
\affiliation{Graduate Institute of Astronomy, National Central University, Taoyuan, Taiwan}
\affiliation{Center for Star and Planet Formation, Globe Institute, University of Copenhagen, Copenhagen, Denmark}
\email{yi.duann@sund.ku.dk}

\author[0000-0002-4701-8916]{Arika Egan}
\affiliation{Johns Hopkins Applied Physics Laboratory, Laurel, MD, USA}
\email{arika.egan@jhuapl.edu}

\author[0000-0002-1002-3674]{Kevin France}
\affiliation{Laboratory for Atmospheric and Space Physics, University of Colorado Boulder, Boulder, CO, USA}
\affiliation{Department of Astrophysical and Planetary Sciences, University of Colorado Boulder, Boulder, CO, USA}
\email{Kevin.France@lasp.colorado.edu}

\author[0000-0002-1397-8169]{Leonardos Gkouvelis}
\affiliation{Instituto de Astrofísica de Andalucía (IAA-CSIC), Granada, Spain}
\email{gkouvelis@iaa.es}

\author[0000-0002-1592-7832]{Xuan Ji(纪璇)
}
\affiliation{Department of the Geophysical Sciences, The University of Chicago, Chicago, IL, USA}
\affiliation{Canadian Institute for Theoretical Astrophysics, University of Toronto, 60 St. George Street, Toronto, ON M5S 3H8, Canada}
\email{xuanji@uchicago.edu}

\author[0000-0002-2875-917X]{Caroline Piaulet-Ghorayeb}
\altaffiliation{E. Margaret Burbidge Postdoctoral Fellow}
\affiliation{Department of Astronomy \& Astrophysics, University of Chicago, Chicago, IL, USA}
\email{carolinepiaulet@uchicago.edu} 

\author[0000-0003-1337-723X]{Keighley E. Rockcliffe} 
\affiliation{University of Maryland Baltimore County, Baltimore, MD, USA}
\affiliation{NASA Goddard Space Flight Center, Greenbelt, MD, USA}
\email{keighley.e.rockcliffe@nasa.gov}

\author[0000-0003-2872-760X]{Ethan Schreyer}
\affiliation{Department of Astronomy and Astrophysics, University of California Santa Cruz, Santa Cruz, CA, USA}
\email{eschreye@ucsc.edu}

\author[0000-0001-6460-0759]{Matthäus Schulik}
\affiliation{Imperial Astrophysics, Department of Physics, Blackett Laboratory, Imperial College London, London, UK}
\affiliation{Department of Earth, Planetary, and Space Sciences, The University of California, Los Angeles, CA, USA}
\email{m.schulik@imperial.ac.uk}

\author[0000-0002-0659-1783]{Michael Zhang}
\altaffiliation{51 Pegasi b Fellow}
\affiliation{Department of Astronomy \& Astrophysics, University of Chicago, Chicago, IL, USA}
\email{zmzhang@uchicago.edu}

% Tier 2 co-authors start here

\author[0000-0002-1199-9759]{Romain Allart}
\affiliation{D\'epartement de Physique, Institut Trottier de Recherche sur les Exoplan\`etes, Universit\'e de Montr\'eal, Montr\'eal, QC, Canada}
\email{romain.allart@umontreal.ca}

\author[0000-0001-8341-2606]{Grace Bischof}
\affiliation{Centre for Research in Earth and Space Science, York University, Toronto, ON, Canada}
\email{gbischof@yorku.ca}

\author[0000-0001-8341-2606]{V. Abby Boehm}
\affiliation{Cornell University, Department of Astronomy and Carl Sagan Institute, Ithaca, NY, USA}
\email{vab55@cornell.edu}

\author[0000-0001-9513-1449]{Hannah Diamond-Lowe}
\affiliation{Space Telescope Science Institute, Baltimore, MD, USA}
\email{hdiamondlowe@stsci.edu}

\author[0000-0001-7189-6463]{Achr\`ene Dyrek}
\affiliation{Space Telescope Science Institute, Baltimore, MD, USA}
\email{adyrek@stsci.edu}

\author[orcid=0009-0002-2773-084X,sname='Makayla Frisse']{Makayla Frisse}
\affiliation{University of Florida, Department of Astronomy, Gainesville, FL, USA}
\email{m.frisse@ufl.edu}

\author[0000-0002-5258-6846]{Eric Gaidos}
\affiliation{Department of Earth Sciences, University of Hawai'i at M\={a}noa, Honolulu, HI, USA}
\email{gaidos@hawaii.edu}

\author[0000-0001-6878-4866]{Joshua Krissansen-Totton}
\affiliation{Department of Earth and Space Sciences, University of Washington, Seattle, WA, USA}
\email{joshkt@uw.edu} 

\author[0009-0009-6718-6595]{Skylar S. Larsen}
\affiliation{Cornell University, Department of Astronomy and Carl Sagan Institute, Ithaca, NY, USA}
\email{ssl248@cornell.edu} 

\author[0000-0003-0445-8011]{Alexandra Lehtmets}
\affiliation{Stellar Physics Department, Tartu Observatory, University of Tartu, T\~{o}ravere, Estonia}
\email{alexandra.lehtmets@ut.ee}

\author[0000-0003-0473-6931]{Patrick McCreery}
\affiliation{William H. Miller III Department of Physics \& Astronomy, Johns Hopkins University, Baltimore, MD, USA}
\email{pmccree2@jhu.edu}

\author[0009-0001-6922-1261]{Georgia Mraz}
\affiliation{Department of Physics and Trottier Space Institute, McGill University, Montr\'eal, QC, Canada}
\email{georgia.mraz@mail.mcgill.ca}

\author[0000-0003-2066-8959]{Jaume Orell-Miquel}
\affiliation{Department of Astronomy, University of Texas at Austin, Austin, TX, USA}
\email{jaume.miquel@austin.utexas.edu}

\author[0000-0002-1533-9029]{Emily K. Pass}
\affiliation{Kavli Institute for Astrophysics and Space Research, Massachusetts Institute of Technology, Cambridge, MA, USA}
\email{epass@mit.edu} 

\author[0000-0002-1056-3144]{Lakeisha M. Ramos Rosado}
\affiliation{William H. Miller III Department of Physics \& Astronomy, Johns Hopkins University, Baltimore, MD, USA}
\email{lramosr1@jhu.edu}

\author[0000-0001-9518-9691]{Morgan Saidel}
\affiliation{Division of Geological and Planetary Sciences, California Institute of Technology, Pasadena, CA, USA}
\email{msaidel@caltech.edu}

\author[0000-0003-2915-5025]{Laura Schaefer}
\affiliation{Department of Earth \& Planetary Sciences, Stanford University, Stanford, CA, USA}
\email{lkschaef@stanford.edu}

\author[0009-0008-1115-8774]{R. Sander Somers}
\affiliation{Department of Astronomy, University of Maryland, College Park, MD, USA}
\email{rssomers@umd.edu}

\author[0000-0002-5547-3775]{Jessica J. Spake}
\affiliation{The Observatories of the Carnegie Institution for Science, 813 Santa Barbara Street, Pasadena, CA 91101, USA}
\email{jspake@carnegiescience.edu}

\author[0000-0003-2457-2890]{Trent B. Thomas}
\affiliation{Department of Earth and Space Sciences, University of Washington, Seattle, WA, USA}
\email{tbthomas@uw.edu} 

\author[0000-0001-5371-2675]{A.~A.~Vidotto}
\affiliation{Leiden Observatory, Leiden University, Leiden, The Netherlands}
\email{vidotto@strw.leidenuniv.nl} 

\author[0000-0003-2527-1475]{Shreyas~Vissapragada} 
\affiliation{The Observatories of the Carnegie Institution for Science, 813 Santa Barbara Street, Pasadena, CA 91101, USA}
\email{svissapragada@carnegiescience.edu}

\author[0000-0003-4241-7413]{Megan Weiner Mansfield}
\affiliation{Department of Astronomy, University of Maryland, College Park, MD, USA}
\email{mwm@umd.edu}

% Tier 3 co-authors start here
\author[0000-0002-4586-748X]{Andrea Caldiroli}
\affiliation{Como Lake Center for Astrophysics (CLAP), DiSAT, University of Insubria, Como, Italy}
\email{a.caldiroli@uninsubria.it}

\author[0000-0002-8466-5469]{Collin Cherubim}
\affiliation{Department of the Geophysical Sciences, The University of Chicago, Chicago, IL, USA}
\email{ccherubim@g.harvard.edu}

\author[0009-0007-1528-5394]{Anselmo Falorca}
\affiliation{Leiden Observatory, Leiden University, Leiden, The Netherlands}
\email{falorca@strw.leidenuniv.nl}

\author[0000-0003-3290-818X]{Renata Frelikh}
\affiliation{Laboratory for Atmospheric and Space Physics, University of Colorado Boulder, Boulder, CO, USA}
\affiliation{Astrophysics Group, Department of Physics, Imperial College London, London, UK}
\email{renata.frelikh@lasp.colorado.edu}

\author[0000-0002-2587-0841]{Megan T. Gialluca}
\affiliation{Department of Astronomy and Astrobiology Program, University of Washington, Seattle, WA, USA}
\email{gialluca@uw.edu}

\author[0000-0002-8636-3309]{Keri Hoadley}
\affiliation{University of Florida, Department of Astronomy, Bryant Space Science Center, Gainesville, FL, USA}
\email{khoadley@ufl.edu}

\author[0000-0002-8636-3309]{George King}
\affiliation{University of Warwick, Department of Physics, Coventry, UK}
\email{george.king.3@warwick.ac.uk}

\author[0000-0001-6082-1175]{Fabio Lesjak}
\affiliation{Leibniz-Institut für Astrophysik Potsdam (AIP), Potsdam, Germany}
\email{flesjak@aip.de}

\author[0000-0001-5716-6851]{Matthew C. H. Leung}
\affiliation{Center for Astrophysics \textbar{} Harvard \& Smithsonian, Cambridge, MA, USA}
\email{matthew.leung@cfa.harvard.edu}

\author[0009-0000-3527-8860]{Ava Morrissey}
\affiliation{The Observatories of the Carnegie Institution for Science, 813 Santa Barbara Street, Pasadena, CA 91101, USA}
\email{amorrissey@carnegiescience.edu}

\author[0009-0000-5587-7297]{Barron K. Nguyen}
\affiliation{Department of Earth \& Planetary Sciences, Stanford University, Stanford, CA, USA}
\email{nguyenbk@stanford.edu}

\correspondingauthor{Leonardo A. Dos Santos}
\email{ldsantos@stsci.edu}

\begin{abstract}
The competition between atmospheric mass loss through escape to space versus replenishment by outgassing determines the formation, evolution, and ultimate fate of planetary atmospheres inside and outside the Solar System. New discoveries have been possible through space-based spectroscopy in a wide range of wavelengths, high-resolution ground-based spectroscopy in the optical and near-infrared, and in situ Solar System exploration. Providing theoretical models to interpret these observations remains an important challenge to advance our knowledge on the subject. On November 4-7, 2025, we held a science workshop entitled Atmospheric Escape and Replenishment in Planetary Systems, at the Space Telescope Science Institute. Our objective was to convene leading experts on theory, observations and instrumentation to answer key science questions related to atmospheric escape and replenishment. We identified which of these questions can already be answered, those that still need work and which ones will be the drivers for future research. In this manuscript, we provide a summary of the workshop and discuss strategies for advancing the field in light of new techniques, discoveries and new instruments.
\end{abstract}

%% PASP uses Unified Astronomy Thesaurus (UAT) concepts:



\section{Introduction} \label{sec:Intro}

The ability of a planet to retain an atmosphere over time has been a question for scientific investigation over the past two centuries \citep{Waterston1843, Waterston1892}. The first studies of the Solar System rocky planets provided the theoretical stepping stones towards understanding atmospheric escape \citep{Opik1963, Chamberlain1963, Hunten1987}. Atmospheric escape is the loss of a planet's atmosphere to space occurring when atmospheric particles gain enough energy to overcome the planet's gravitational attraction, whether in the near-hydrostatic \citep{Jeans1925} or hydrodynamic regimes \citep{Watson1981}. In the realm of observations, \citet{Spitzer1949} discussed some of the early evidence for the presence of hot, upper-atmospheric atoms on Earth, indicating that a fraction of them have high enough velocity to escape. A more detailed discussion on the Earth's current escape is presented in \citet{Hunten1974}, where the authors show how the preferential escape of hydrogen can drive atmospheric oxidation and influence its early evolution. In other planets, Mars and Venus have been extensively studied in this context \citep[e.g.,][]{Owen1977, Hoffman1980, McElroy1982, Jakosky2015b} and provide excellent testbeds for the most sophisticated physical models of atmospheric escape and evolution \citep[e.g.,][]{Jakosky1997, Brain2016}. 

One of the main open questions immediately following up to the discovery of the first extrasolar planet \citep{Mayor1995} was whether a Jupiter-sized planet could sustain an envelope while orbiting so close to its host star \citep{Guillot1996}. A few years later, we saw, in fact, major strides in observations of atmospheric escape. Utilizing the \emph{Hubble Space Telescope} (\emph{HST}), \citet{VidalMadjar2003} detected a large neutral hydrogen (H\,{\sc i}) cloud around the hot Jupiter HD~209458b, whose morphology implied that the planet was losing its atmosphere at a rate several orders of magnitude higher than that on Earth. The observation of hydrodynamic escape from a Jupiter-sized exoplanet opened a new discovery space, where hydrodynamic escape is measured in real time \citep[e.g.,][]{Ehrenreich2015, Fossati2010, DosSantos2023}. In addition, such observations can now be widely carried out from the ground, enabled by the identification of metastable helium (He\,{\sc i}) as an accessible tracer of escaping atmospheres and recent advances in high-resolution spectroscopy and telluric correction \citep[e.g.,][]{Oklopcic2018, Allart2018, Nortmann2018}. Other escape tracers accessible from the ground are H\,{\sc i} Balmer-$\alpha$ and Paschen-$\beta$, though they tend to be observed more often in ultrahot gas giants \citep{Jensen2012, Cauley2017, Yan2021, Wyttenbach2020, Seidel2025}.

\begin{figure}
    \centering
    \includegraphics[width=0.95\linewidth]{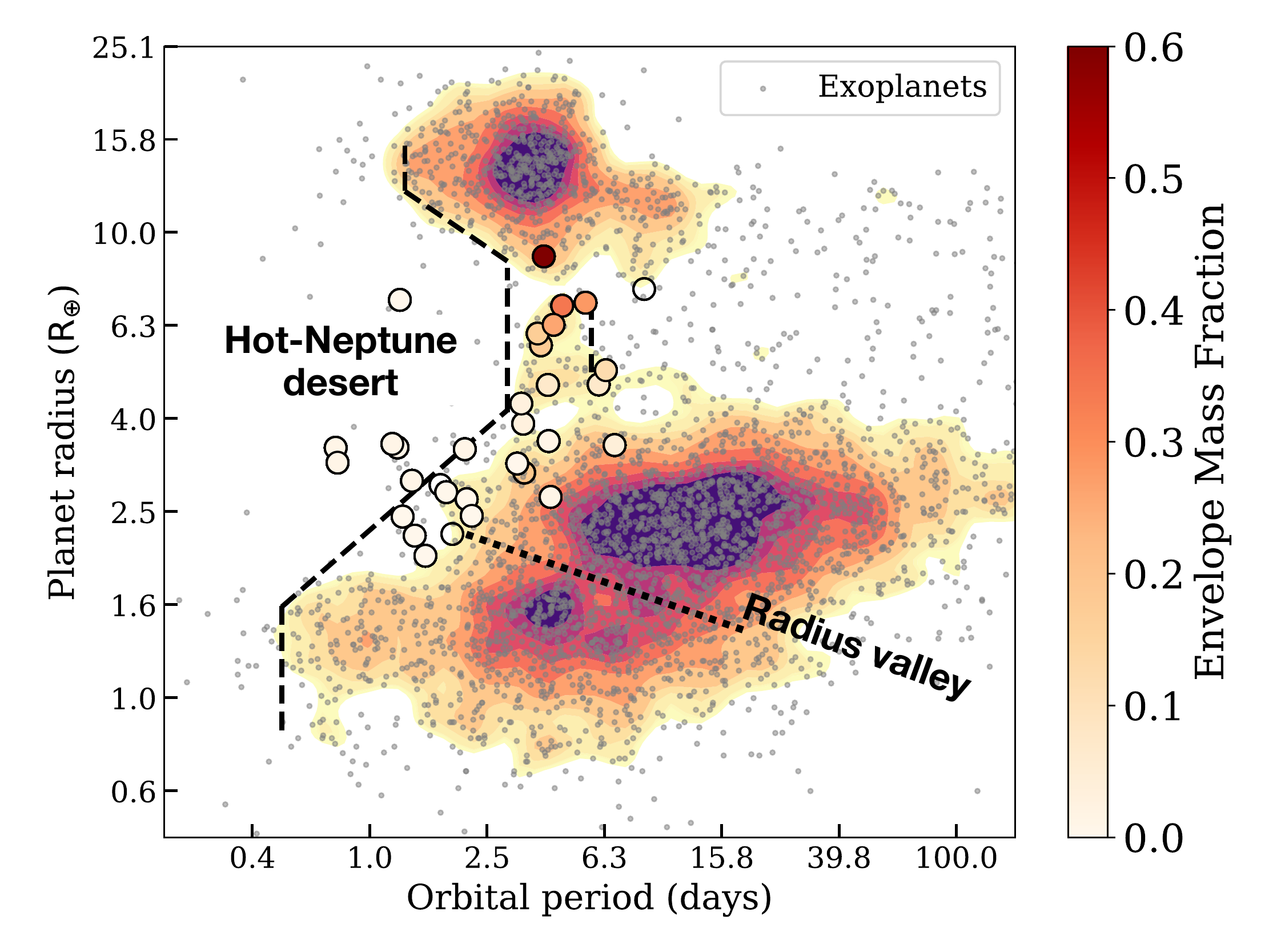}
    \caption{Population of known transiting exoplanets. Two features that are related to the evolutionary impact of atmospheric escape are highlighted: the hot-Neptune desert and the radius valley (approximate location). Adapted from \citet{Doyle2025}.}
    \label{fig:pop}
\end{figure}

Akin to our indirect inferences about the evolution of atmospheres of the Solar System planets, we have also found indirect evidence for the secular impact of atmospheric escape on exoplanets. Perhaps the two most impactful discoveries are the hot-Neptune desert, a region characterized by the scarcity of Neptune-sized planets on short-period orbits \citep[$P \lesssim 3$--$5$ days, $M_p \sim 0.03$--$0.3~M_{\rm Jup}$, $R_p \sim$ 0.18--0.54 $R_{\rm Jup}$;][]{Szabo2011, Mazeh2016, Matsakos2016}, and the radius valley, an observed dearth of planets around $1.8$~R$_{\oplus}$ \citep[][see Figure \ref{fig:pop}]{Lopez2013, Owen2017, Fulton2017}. While the exact mechanisms that carve these two demographic features are still under extensive investigation, it seems that atmospheric escape could be one of the underlying causes for their existence.

In the last few years, rocky planets orbiting M dwarfs have received a significant amount of scrutiny, particularly after the launch of the \emph{Transiting Exoplanets Survey Satellite} (\emph{TESS}) and the \emph{James Webb Space Telescope} (\emph{JWST}). The reason for that is many-fold, but this focus stems mostly from the fact that M dwarfs are the most common type of star in the solar neighborhood and their smaller size compared to other stars provides the most favorable signal for transmission spectroscopy observations of small exoplanets. Several studies have attempted to detect atmospheres on rocky planets orbiting M dwarfs, providing sometimes hints for the presence of an atmosphere, but most have yielded inconclusive results \citep[e.g.,][]{Seager2009, DeWit2016, Bourrier2017b, Kreidberg2019, DLowe2023, Bennett2025}. Both theory and observation indicate that M dwarfs are proportionally much more active than earlier-type stars and remain as such for longer, which decreases the possibility of a rocky planet to retain an atmosphere \citep[e.g.,][]{Luger2015, Shields2016, Bolmont2017, France2020}. 

On the other hand, it is also possible that some of these planets exhibit volcanic activity that produces outgassing, and potentially replenishes a secondary atmosphere. The main conditions to maximize replenishment are two-fold: possessing a supply of volatiles in the planetary interior and sufficient heat to drive melting or metamorphism \citep[][]{Jackson2008}. Simulations predict that some rocky planets may have enough outgassing to sustain secondary atmospheres \citep[e.g.,][]{Schaefer2009, thomas2025statistical,Gkouvelis2025}, but it is yet unclear if the gas can be retained \citep{Gialluca2024,Gialluca2026coupled}. This balance between escape and replenishment is precisely one of the most pressing questions of planetary evolution currently, and observations with \emph{JWST} may give us the first hints on an answer \citep{Hu2024, Teske2025}.

In this manuscript, we elaborate on all of these aspects based on the contributed material presented at the Atmospheric Escape and Replenishment in Planetary Systems, held at the Space Telescope Science Institute on November 4-7, 2025. The main objective of this workshop was to answer the following scientific questions:

\begin{itemize}
    \item What observational strategies maximize information content about the physics of atmospheric escape?
    \item What observational strategies maximize information content about the presence or properties of secondary atmospheres?
    \item What are the conditions necessary for outgassing a secondary atmosphere?
    \item Can rocky planets around M dwarfs retain detectable secondary atmospheres?
    \item What is the role of atmospheric chemical makeup in regulating hydrodynamic escape?
    \item How can we accurately describe the physics that shape upper atmospheres?
\end{itemize}

We discuss the state of the art theoretical aspects and observations related to the following topics: the physics of atmospheric escape (\S \ref{sec:physics_escape}), the physics of outgassing and volcanism (\S \ref{sec:physics_replenishment}), observations of atmospheric escape (\S \ref{sec:obs_escape}), and observations of secondary atmospheres in exoplanets (\S \ref{sec:obs_secondary}). Finally, we present the conclusions and future outlook of these topics in \S \ref{sec:conclusions}.

\section{Physics of atmospheric escape and retention} \label{sec:physics_escape}

\subsection{Aeronomy}\label{sec:aeronomy}

Aeronomy is traditionally the study of the upper atmospheres of planets \citep{bankskockarts1973}. Upper atmospheres are broadly defined as the region between the convective tropospheres and the planetary exobase. The structure of the upper atmosphere is determined by mass transport from the lower atmosphere, energy input from the star in the form of electromagnetic radiation and the stellar wind, physicochemical and photochemical processes in between and, ultimately, mass loss into space. 

\subsubsection{Escape regimes}

Atmospheric escape mechanisms are commonly classified into thermal and non-thermal processes \citep{Gronoff2020}. The exobase approximately marks the transition from collision-dominated to collisionless behavior, although its relevance depends on the escape regime. In the classical Jeans approximation, thermal escape arises from particles in the high-velocity tail of a locally Maxwellian velocity distribution, $f(v)$, that have sufficient energy to escape near the exobase \citep{Jeans1925,Gronoff2020}. However, atmospheric particle velocity distributions generally exhibit deviations from an ideal Maxwellian, particularly near and above the exobase, owing to the preferential escape of high-energy particles and other non-equilibrium kinetic processes. The distinction between thermal and non-thermal escape therefore cannot be based solely on whether $f(v)$ is Maxwellian. Non-thermal escape involves additional energy or momentum transfer mechanisms that may produce suprathermal, non-Maxwellian particle populations. Examples include the production of energetic neutral particles through photochemical reactions, sputtering by precipitating energetic ions, and ion acceleration through stellar-wind-driven pickup processes \citep{lammer2018,gunell2018,Gronoff2020}.

With sufficient upper-atmospheric heating, an atmosphere may develop an outward bulk flow, for which a modified Jeans prescription has sometimes been adopted at the exobase \citep{Yelle2004,Volkov2011b, Modirrousta-Galian2026}. 
When collisions are sufficiently frequent for a fluid description to remain valid, pressure gradients can accelerate the bulk outflow \citep{Watson1981,2009ApJ...693...23M}. Depending on the heating and boundary conditions, this outflow may remain subsonic or become transonic, provided the sonic point lies within the collisional domain \citep{Parker1958,Johnson2013}. For a transonic wind, the mass-loss rate is determined by the hydrodynamic flow rather than by Jeans effusion at a hydrostatic exobase. Although a collisionless region may still exist farther out, it does not control the upstream transonic wind solution.

Across the known exoplanet population (and Solar-System planets), the relevant parameters influencing escape vary widely. Different planetary bodies are subjected to differing bolometric and high-energy stellar flux, initial atmospheric conditions, planetary magnetic field strengths, and stellar wind environments. This large parameter space leads to a wide diversity of possible upper atmospheric structures and escape regimes.

\begin{figure}[h]
\centering
\includegraphics[width = 0.45\textwidth]{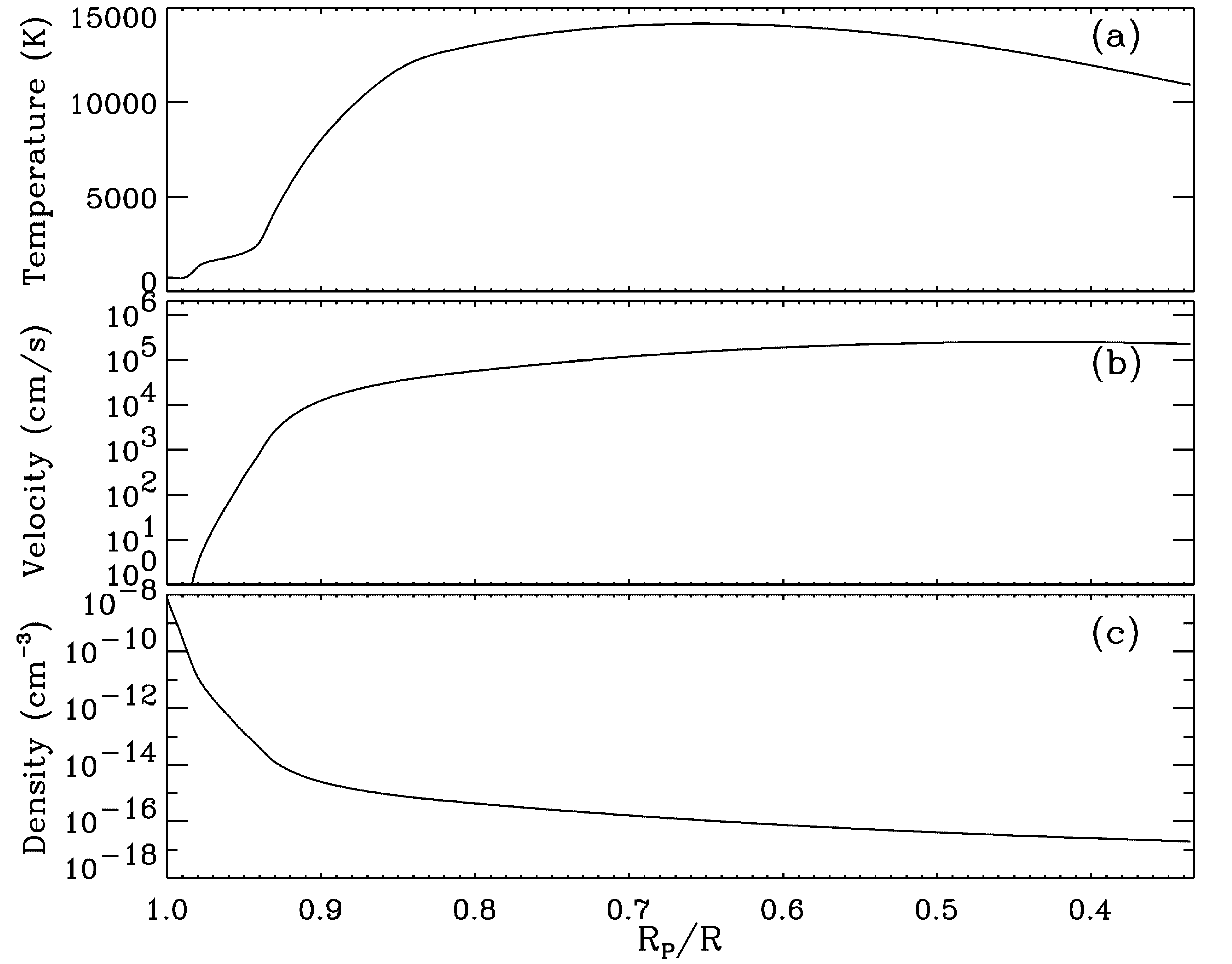}
\includegraphics[width = 0.48\textwidth]{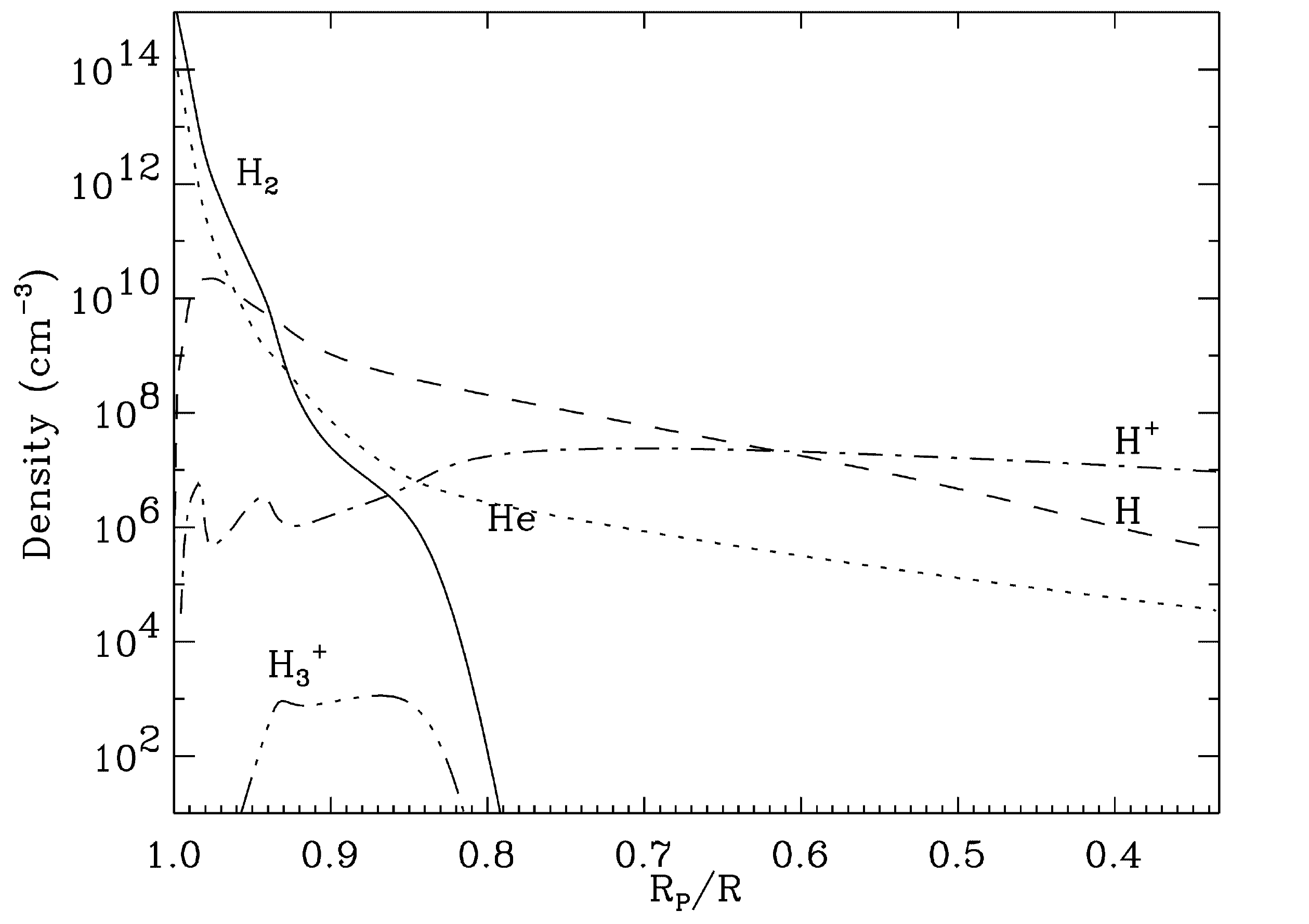}
\caption{Outflow profiles for a typical Hot Jupiter (with properties similar to HD209458b) around a Sun-like star. Reprinted from Icarus, Vol 170, Yelle et al., Aeronomy of extra-solar giant planets at small orbital distances, Pages 167-179, \copyright 2004, with permission from Elsevier.}
\label{fig:HJ_escape}
\end{figure}

Numerical studies of hot Jupiter aeronomy show that thermospheres experience strong photoionization heating. This process dissociates molecular hydrogen and creates a largely atomic and ionized region with temperatures reaching $\sim 10{,}000$\,K , driving an outflow $\sim 10\text{s} \text{ km s}^{-1}$  \citep{Yelle2004, Munoz2007, 2009ApJ...693...23M}. Figure~\ref{fig:HJ_escape} shows one such simulation for a HD~209458b-like planet by \citet{Yelle2004}.

\begin{figure}[h]
\centering
\includegraphics[width = 0.45\textwidth]{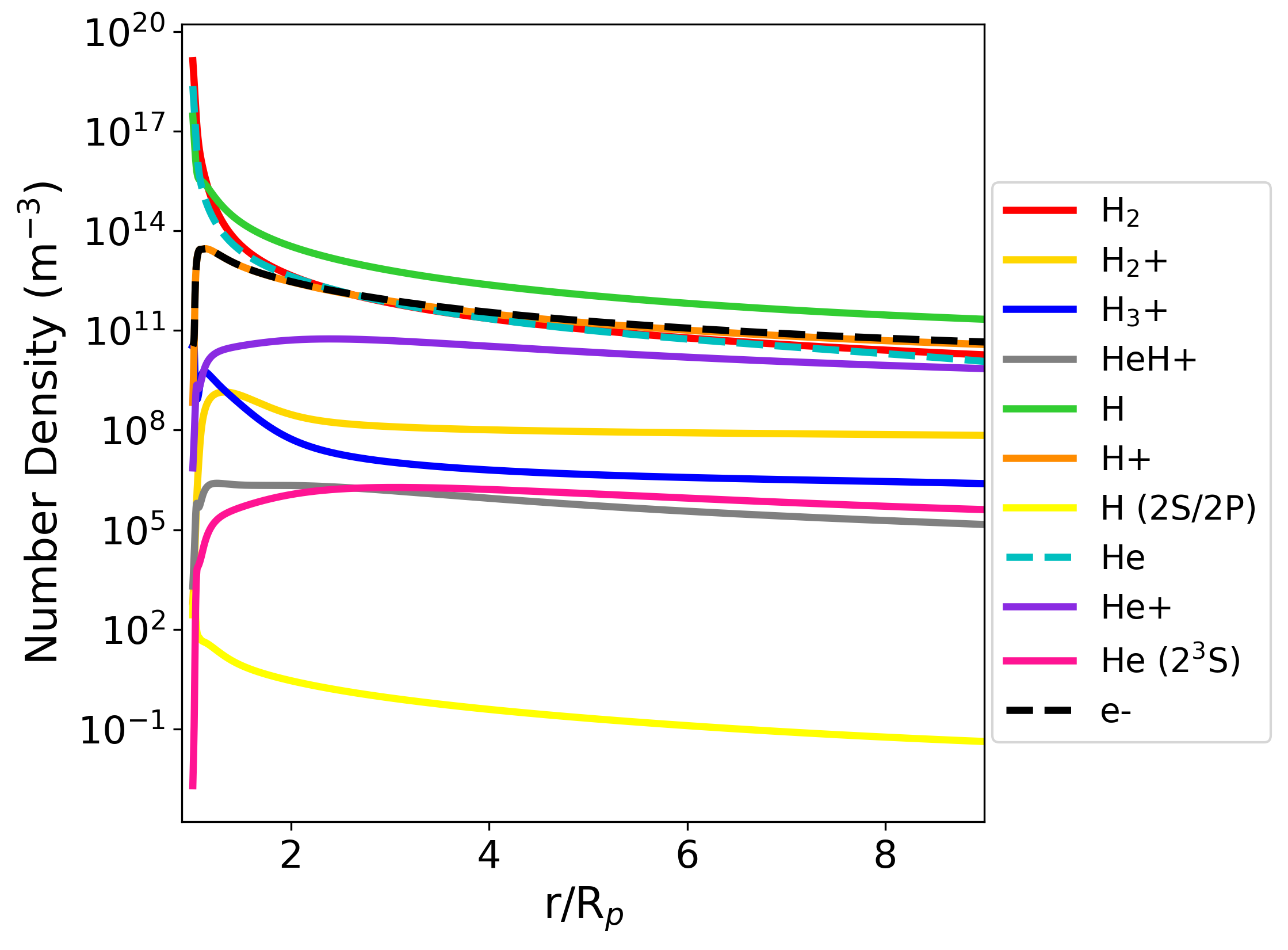}
\includegraphics[width = 0.48\textwidth]{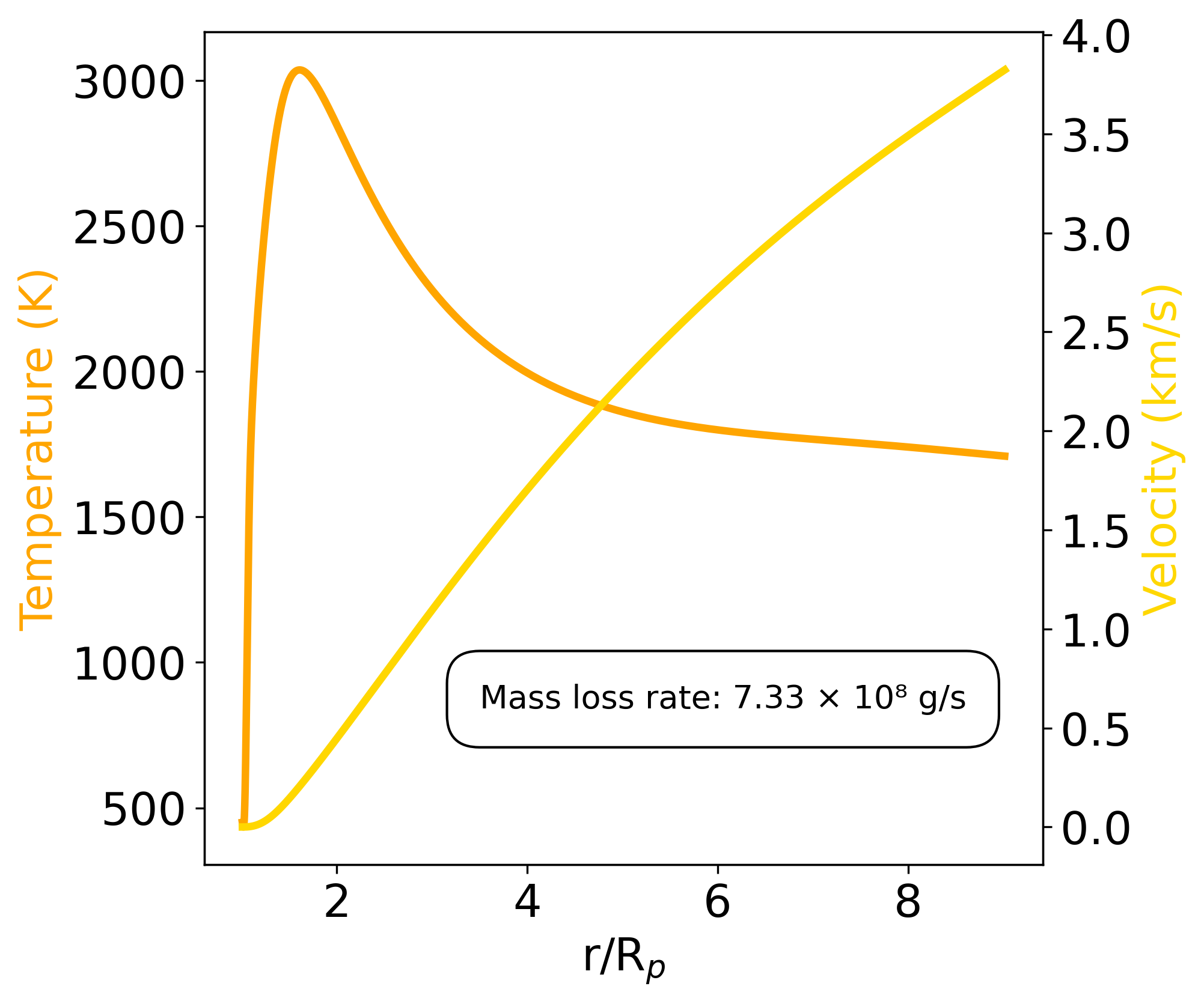}
\caption{Outflow profiles for the representative sub-Neptune GJ~1214b. Figure adapted from \citet{Taylor2026}.}
\label{fig:SN_escape}
\end{figure}

In contrast to hot Jupiters, sub-Neptune atmospheres are often expected to be more enriched in heavy elements, meaning that a much wider range of atomic and molecular species can influence the thermodynamic and chemical structure of the upper atmosphere \citep{Guzman2022, Kim2023, Saidel2025}. Furthermore, the gravitational potential is shallower, so the gas is typically not heated to the same high temperatures required to drive escape from giant planets; therefore, molecules may not dissociate in these planets \citep[see Figure \ref{fig:SN_escape};][]{Taylor2026}. As a result, the energy balance of the escaping gas depends sensitively on the atmospheric composition, and what is entrained in the outflow.  

High-mean molecular weight secondary atmospheres are very compact compared to their hydrogen-rich counterparts. This can shift their escape regime toward ballistic loss from the exobase. However, atmospheres dominated by heavier species, such as Earth-like \citep{Johnstone2019,Chatterjee&Pierrehumbert} and steam compositions \citep{Johnstone_2020,2023Munoz}, can also undergo transonic escape under sufficiently strong XUV heating. Radiative cooling by atoms, ions, and molecules can substantially suppress thermal mass loss. For an Earth-like N$_2$--O$_2$ atmosphere, \citet{Nakayama_2022} found that atomic line cooling can maintain a nearly hydrostatic thermosphere under intense XUV irradiation. However, \cite{Nakayama_2022} adopt a \textit{neutral} Jeans-effusion upper boundary condition for conditions under which their model atmospheres are fully ionized. \cite{Chatterjee&Pierrehumbert} suggest that the ambipolar electric field from electrons dragging out ions promotes escape such that the hydrostatic ansatz breaks down and hydrodynamic escape can be driven at less than the highest XUV flux considered of $\sim 1000 \times$ present Earth levels.  Hydrodynamic calculations for H$_2$O-rich envelopes likewise indicate that molecular cooling can strongly reduce mass loss without necessarily shifting escape to the Jeans regime \citep{yoshida_2025}. In strongly photoionized upper atmospheres, neutral and ion populations need not share the same collisional boundary. The neutral exobase is approximately defined where the neutral mean free path becomes comparable to the local density scale height, whereas the corresponding transition for ions depends on ion--neutral and Coulomb collision frequencies, as well as the plasma density and temperature. Consequently, the separation between these boundaries is system-dependent rather than universal.

The presence of planetary magnetic fields can have a direct impact on the outflow. In the Solar System planets, the existence of a magnetic field is an important parameter, as it mediates some non-thermal escape processes, although it is not clear whether a magnetic field actually lowers or increases escape rates \citep{Gronoff2020}. This may extend to terrestrial exoplanets harboring magnetic fields. Magnetic fields can channel plasma along closed field lines, potentially confining portions of the outflow \citep{Owen2014}. In some cases, this magnetic confinement can reduce the global mass-loss rate by limiting the fraction of the atmosphere that can freely escape. At the same time, magnetic control of the plasma flow can significantly modify the geometry and density distribution of the escaping gas, which in turn affects the observational signatures used to detect and characterize atmospheric escape \citep{schreyer2024}. 

\subsection{The role of atmospheric composition in mass loss}\label{sec:makeup}

To first order, atmospheric escape may be described within the energy-limited approximation, in which a fraction of the incident high-energy stellar flux is converted into mechanical work (e.g. \citealt{Watson1981, Johnson2013, Lammer2016, Owen2016, Stokl2016, Fossati2017}):
\begin{equation}
    \dot{M} = \frac{\eta \pi R_{\rm p}^3 F_{\rm XUV}}{G M_{\rm p} K},
    \label{eq:energy-limited mass loss}
\end{equation}
where $R_{\rm p}$ is the planetary radius, $M_{\rm p}$ is the planetary mass, $\dot{M}$ is the planet's mass loss rate, $\eta$ the heating efficiency, $F_{\rm XUV}$ the stellar high-energy flux, and $K$ accounts for Roche lobe effects \citep{Erkaev2007}. Even in this simplified scenario for atmospheric escape, in which stellar extreme ultraviolet (EUV; 100~--~911~\AA) and X-rays ($< 100$~\AA,  also referred as XUV when combined with EUV) heat the upper atmosphere, driving a hydrodynamic flow that reaches escape velocity, the chemical details of the atmosphere complicate the picture. Most basically, the heavy element abundance (metallicity) changes the mean molecular weight $\bar{\mu}$ (in amu), which in turn controls the atmospheric scale height $h$:

\begin{equation}
    h = \frac{k_BT}{\bar{\mu}m_pg} \mathrm{,}
    \label{eq:scaleheight}
\end{equation}where $k_B$ is Boltzmann's constant, $T$ is the temperature, $m_p$ is the proton mass and $g$ is the gravitational acceleration. Increasing the mean molecular weight in a planet's atmosphere decreases the scale height. This in turn ``compresses" the structure of the upper atmosphere, resulting in the absorption of ionizing and heating XUV photons at lower altitudes, deeper in the potential well of the planet. As a result, it requires more work to lift the escaping atmosphere out of the planet's potential well and the mass loss rate decreases.

\subsubsection{Mass-loss suppression}

Before considering the influence of elements heavier than helium, variations in the relative H/He abundance, even in the limiting case of a pure H+He atmosphere, exert a first-order control on atmospheric escape. Changes in the helium fraction alter the thermodynamic structure of the upper atmosphere and, in turn, the efficiency of the outflow, with helium-poor compositions yielding systematically higher temperatures and enhanced mass loss rates \citep{dosSantos:2022}. This highlights that escape is regulated not solely by metal enrichment, but also by the partitioning of the dominant light species \citep{McCreery_2025}. Consequently, composition-dependent escape thus arises even in metal-free atmospheres, adding further complexity to models of atmospheric mass loss.

Although irradiation and gravity set the global energy budget, the efficiency term also depends sensitively on atmospheric composition through radiative heating and cooling. Given the large X-ray photoionization cross-sections of certain atomic species (C, N, O, Ne, Mg, etc.) relative to the cross section of atomic hydrogen, some metal species can have an outsized impact on the absorption of high-energy radiation. Though these species are efficient absorbers, they and their molecular counterparts are also often efficient radiators. Metals and molecules thus modify opacities and energy deposition, potentially inducing temperature inversions or enhanced cooling layers (e.g. \citealt{Fortney2008, Lothringer2019, Coulombe2023, Wyttenbach2017, Huang2023}). Since higher metallicity can promote radiative cooling in the upper atmosphere, it alters the escape rate and vertical structure \citep[e.g.,][]{broome_wind-ae_2025, taylor_2025, Taylor2026}.

Atomic line cooling is less important in low-temperature ($<3000$\,K) flows, which typically consist of molecules with infrared transitions \citep[][]{Nakayama_2022}. The importance of cooling by H$_3^+$ in limiting escape from hot Jupiters was highlighted by \citet{Yelle2004} and \citet{Koskinen2007}. Following \citet{2022ApJ...934..137Y,2024ApJ...967...95K}, which looked at the effect of cooling by water and its photochemical products OH and OH$^{+}$ on escape from H-rich primordial atmospheres of Earth--like planets, \citet{yoshida_2025} investigated the role of water and its photolytic product OH in regulating the escape of H-rich atmospheres of sub-Neptunes.  In particular, they showed that order of magnitude changes in the abundance of H$_2$O at the 0.1 mbar level, or OH at higher pressure altitudes, produces a factor of 10 difference in escape rates, which over Gyr timescales determine whether a sub-Neptune planet loses its primordial envelope and evolves into a super-Earth. Large changes in upper atmospheric H$_2$O abundance can occur at about one terrestrial irradiance level due to saturation/condensation, with potentially significant implications for the lifetime of sub-Neptunes inside and immediately interior to the ``habitable zone" around M dwarfs. The use of chemical kinetic networks, as opposed to LTE, is essential for modeling low-density outflows, but the number of included species is highly limited by computational feasibility. Future work will need to include carbon-bearing molecules (CO, CH$_4$, and CO$_2$) as additional coolants; CO$_2$ is an important coolant and infrared (IR) absorber in the middle atmosphere of present-day Earth and may have played a critical role in regulating escape from rocky planets of the Solar System \citep{johnstone2018}. In cases of extreme irradiance, the high temperatures of outflows will dissociate any molecules and instead cooling by atomic line emission (e.g., by oxygen) may regulate the escape of atmospheres of rocky planets \citep{Nakayama_2022,Chatterjee&Pierrehumbert}. 

Generally, the physics of visible and infrared radiation transport in the lower atmosphere plays an increasing role in regulating mass-loss \citep{misener2025gammamodel} for low-mass planets and high-metallicity atmospheres. Particularly when all UV absorption radii are located outside the planetary Hill-sphere mass-loss transitions into the so-called "core-powered" regime \citep{ginzburg2018}, in which the ultimate work performed to lift mass is done by the stellar blackbody radiation. In this regime the mass-loss rates are determined by the non-isothermal temperature structure resulting from balancing radiation channels, as opposed to only the FUV radiation. The opacity structures of real molecules then determine temperature profiles \cite[][and references therein]{guillot2010}, and the mass-loss yields modified Parker winds \cite{schulik2025gammamodel}.

\begin{figure}[h]
    \centering
    \includegraphics[width=\linewidth]{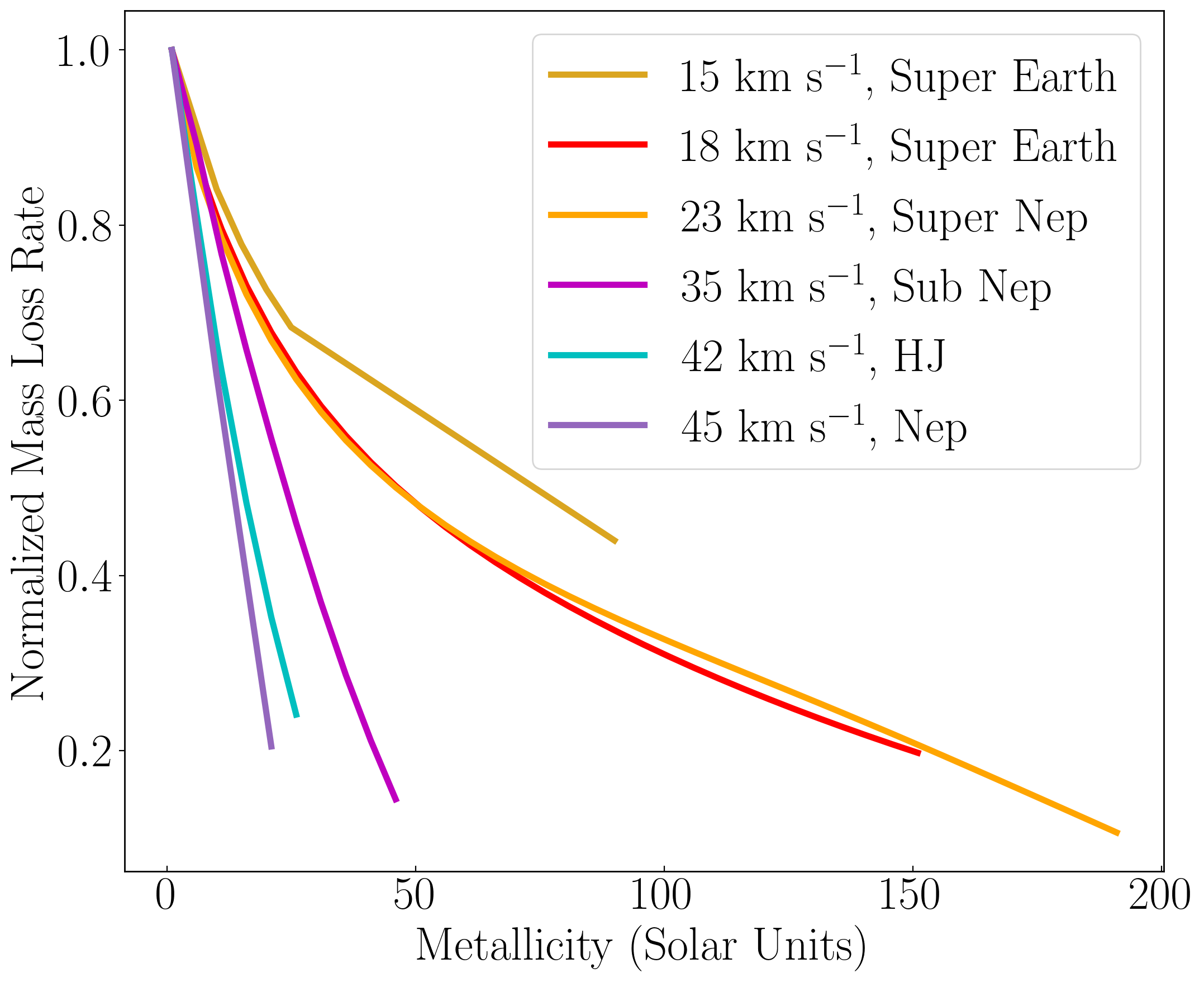}
    \caption{Normalized photoevaporative mass loss rates as a function of upper atmosphere metallicity. For planets at 0.05 au around a solar-like star with XUV flux of 1095 ergs s$^{-1}$ cm$^{-2}$. Produced using Wind-AE \citep{2025Broome}, which assumes all atomic species are entrained in the outflow and, therefore, likely returns lower mass loss rates than a fractionating atmosphere will. }
    \label{fig:metallicity_slope}
\end{figure}

The reduction in mass loss rate with increased metallicity seems to be steeper for planets with lower escape velocities than for planets with high escape velocities (Figure \ref{fig:metallicity_slope}, \citealt{2025Broome}). This may have implications for the retention of atmospheres in rocky exoplanets when high metallicity atmospheres and the evolution of mass loss rates as metallicity increases over time when fractionation and replenishment are taken into account. Both atomic metal line cooling (Lyman-$\alpha$,  O\,{\sc i}/O\,{\sc ii}, and C\,{\sc ii}) and increasing $\mu$ with increasing metallicity likely contribute to this reduction in mass loss, with the increasing $\mu$ appearing to be the dominant source for the reasons discussed above.

From the above details it becomes clear that separating the effects of scale height changes, heat capacity and chemistry when heavier species are introduced is also challenging. No separate, single equation of the simplicity of Eqn.\ref{eq:energy-limited mass loss} exists taking into account all those effects in a self-consistent way. However, progress has been made on this front with the introduction of a low-gravity escape regime originally described in the context of solar system mass-loss \citep{Sekiya1980} into exoplanet studies \citep{Tang2025TEMP}. Their formulation includes an explicit solution for $\dot M(\mu)$, valid for very inflated planets. This allows in principle a crucial simplification of evolution models. However, more work is required in order to understand whether similar formulations can be found for compact, high $\mu$ atmospheres. It is to note that in a similar low-gravity regimes\citep{owenschlichting2024} and \citep{misener2026transition} find bolometrically driven, core-powered mass-loss to be active instead.

The reduced mass loss rates can result in observable reductions in the line depths of key atmospheric escape tracers (we refer the reader to Section \ref{sec:obs_escape} for details on observations of escape). \citet{Zhang2022, linssen_2024, Zhang2025, SaidelVissapragada2025} found that as the atmospheric metallicity increases and the mass loss rate is reduced, the metastable He triplet line depth is reduced as well. In fact, the metastable He signal is extremely sensitive to changes in atmospheric metallicity between 10-200$\times$ solar, and in the most severe cases, the helium equivalent width and excess absorption can be reduced by an order of magnitude \citep{SaidelVissapragada2025, Zhang2025}. In this way, metastable He can be a sensitive probe of a planet's atmospheric metallicity. However, care must be taken to verify that reduction in the He signal is not due to another factor such as a lower-than-expected stellar XUV flux \citep[e.g.,][]{VissapragadaMcCreery2024,Garcia-Munoz2025b} or atmospheric fractionation \citep[e.g.,][]{SaidelVissapragada2025,SchulikOwen2025,garciamunoz2025}. 

\subsubsection{Fractionation}\label{sec:frac}

\begin{figure}[h]

\includegraphics[width=0.495\linewidth]{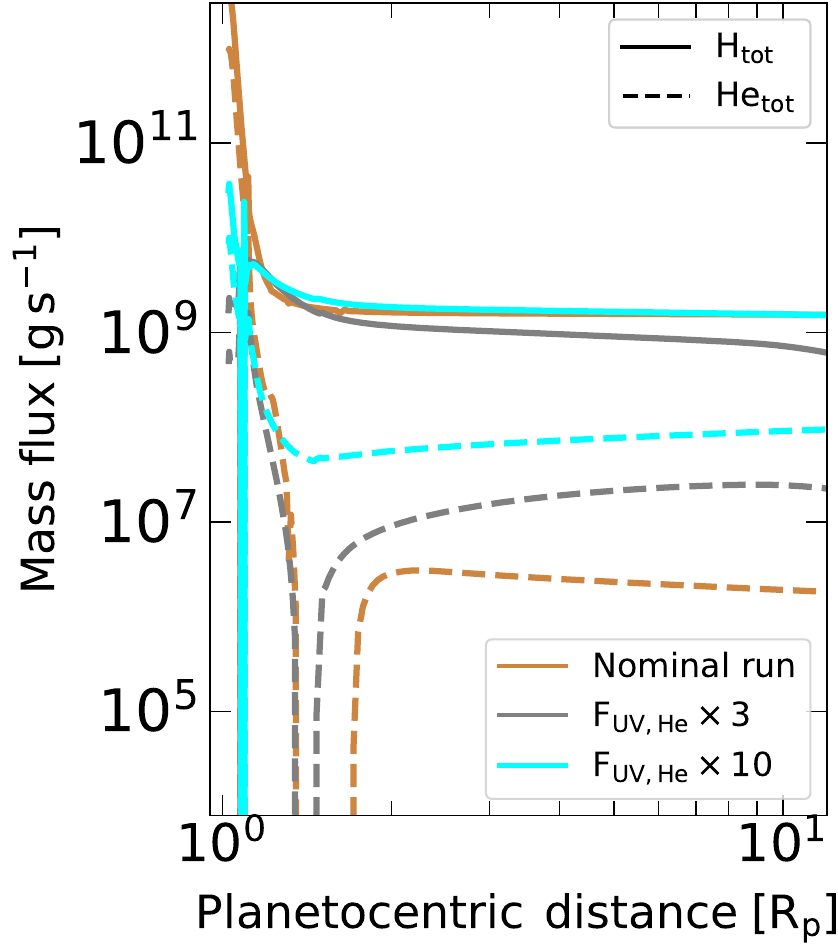}
\includegraphics[width=0.495\linewidth]{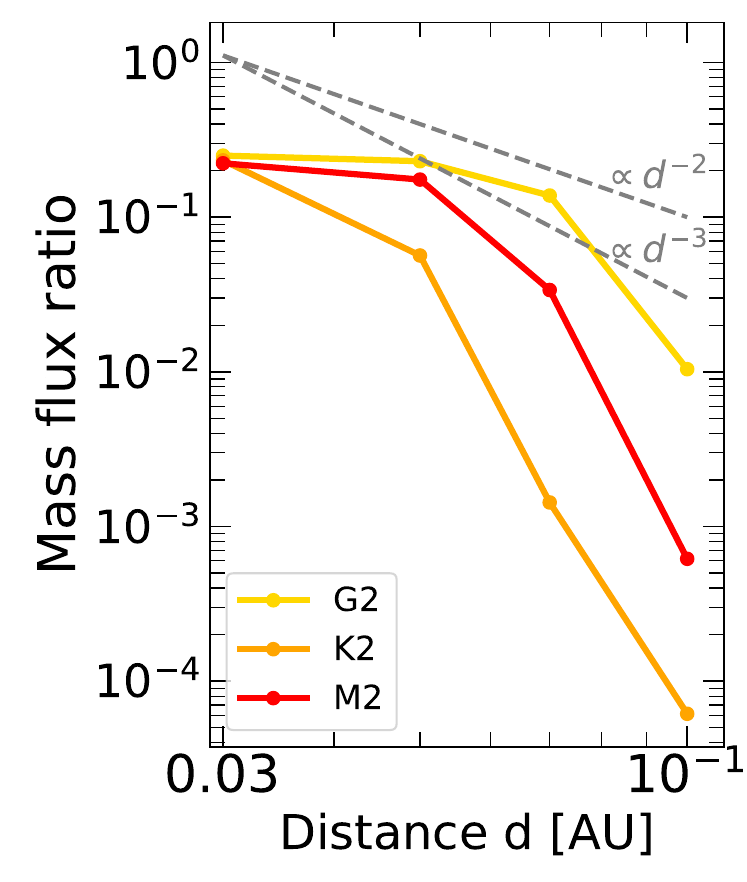}

 \caption{Impact of ionization and stellar tides on fractionation. {\it Left panel:} Increasing the UV flux  shortwards of 24 eV, in which He predominantly absorbs photons, shows that the total He flux $\dot{m}_{\rm He}$ is linearly sensitive to the He-ionizing flux and not solely determined  by $\dot{m}_{\rm H}$, as in \citep{zahnlekasting1986, Hunten1987}. $\rm He^{+}$ is dragged into the outflow, while neutral $\rm He$ fractionates and flows back towards the planet. {\it Right panel:} The mass-flux ratio ${\dot{m}_{\rm He} }/{\dot{m}_H}$ as function of planet-star distance $d$ for stellar spectra of different types. A ratio deviating from a constant value indicates fractionation. This value scales more strongly than either the stellar high-energy flux $S_{UV}\propto d^{-2}$ or tidal force scaling $F_{tidal}\propto d^{-3}$. All simulations analogues of the Hot Jupiter HD189733b run with AIOLOS, adapted from \cite{SchulikOwen2025}. }
    \label{fig:fractionation.}
\end{figure}

Fractionation refers to the differential escape of atmospheric species with different masses, resulting from the partial decoupling of heavy and light species during atmospheric escape. Its strength depends at least on the mass-loss rate of the light species as key control parameter \citep{zahnlekasting1986, zahnle2023} and further on the degree of ionization of the gas as secondary control parameter \citep{zahnle2019, xing2023, SchulikOwen2025}, see an example for H/He rich flows in the left panel of Figure \ref{fig:fractionation.}. When the outflow of a light species, such as hydrogen, is sufficiently strong, collisions can transfer their momentum to heavier species and entrain the latter in the flow. Conversely, when the light-species mass-loss rate is sufficiently low, heavier species can become partially decoupled. They may still escape, but at substantially lower rates, resulting in preferential loss of the light species. In hot Jupiters, the relatively high surface gravity can limit the escape of heavier species and lead to strong fractionation in the outflow, stronger than the scaling laws forcing the outflow (see right panel of Figure \ref{fig:fractionation.}). This process is also important for sub-Neptunes, e.g., water-rich sub-Neptunes, where hydrogen and oxygen have very different atomic masses, and preferential H escape can progressively enrich the residual atmosphere in O, potentially leading to an O-rich atmosphere.

The degree of atmospheric fractionation is described by the fractionation factor \citep{zahnlekasting1986}, 
\begin{equation}
    \chi_i = \frac{\frac{n_iv_i}{n_jv_j}|_{r=r_{sonic}}}{\frac{n_i}{n_j}|_{r=r_{base}}},
\end{equation}
which represents the ratio of the outflow fluxes of the light species $i$ and the heavy species $j$ at the sonic radius to their number density ratio at the base of the outflow. When the light and heavy species become decoupled it is $\chi_i<1$ and the heavy species follows its own, isothermal Parker wind solution with a non-zero mass-loss rate. Building on this hydrodynamic fractionation framework, a simplified solution by \citet{Hunten1987} introduced the crossover mass, which defines the maximum mass of a species that can be effectively carried by the escaping light species. Under such simplification, when the crossover mass falls below the mass of a heavy species (e.g., O), its mass-loss rate becomes zero, in contrast to the complete hydrodynamic solution in \cite{zahnlekasting1986}. Conversely, when the crossover mass exceeds the mass of the heavy species, the latter can be efficiently entrained by the outflow.
This prescription has been adopted in models of the long-term evolution of small exoplanet atmospheres (H/He atmospheres, water-worlds and more varied elemental compositions), \citep[e.g.,][]{Luger2015, hu2015helium, malsky2020, malsky2023, burn_radius_2024, cherubim2024, Cherubim.2025}. Such an approach is computationally efficient and can be readily incorporated into evolutionary calculations over geological timescales. However, the resulting atmospheric composition and escape rates may differ from those obtained from self-consistent solvers.

Multi-species and multi-fluid hydrodynamic models (see \citealt{ma2019} for a detailed comparison of these approaches) can calculate the escape of individual species while solving for the thermal and chemical structure of the atmosphere \citep[e.g.,][]{johnstone2018, Johnstone_2020, schulikbooth2023aiolos, xing2023,taylor_2025, Kubyshkina_evolution_2026}. The mathematical treatment of collisional momentum exchange and interspecies transport is rooted in multicomponent gas and plasma transport theory \citep{burgers1969, schunk1975, schunknagy2009}. For water-rich sub-Neptunes, the thermal structure of the upper atmosphere can be especially important for determining the O escape rate (Chen et al., in prep.). Photoionization can heat the upper atmosphere and increase the temperature and velocity of the H outflow, enhancing the coupling between H and O and leading to more efficient O escape. Analytical approximations may therefore overestimate the degree of fractionation and underestimate the O mass-loss rate.

\subsection{The role of stellar activity}\label{sec:activity}

The stability of atmospheres in sub-Neptunes and rocky planets depends strongly on the high-energy irradiance from the parent star and is therefore linked to the star's activity levels. For example, the Sun's EUV emission varies by up to two orders of magnitude, depending on the wavelength range and timescales \citep{woods2012}. Elevated EUV (100~--~911~\AA) fluxes of 5 – 10 times the present Earth-Sun level, representative of earlier phases in the Sun's history, are predicted to drive rapid mass loss from terrestrial atmospheres \citep{Tian2008, 2015Tu}. 
In contrast, \citet{Nakayama_2022} demonstrated that cooling from electron-impact excitation of atomic lines can counteract enhanced XUV heating, suppressing the escape of an Earth-like atmosphere. \citet{Chatterjee&Pierrehumbert} found that this ability of atomic line cooling to limit escape depends strongly on gravitational binding: it is least effective for sub-Earths and most effective for super-Earths. Still, the young Sun energy input likely played a significant role in the evolution of planets in our own solar system \citep[e.g., Mars;][]{Lillis2017, Lee2018} and fundamentally shifts our interpretation of and predictions for which exoplanets likely host long-lived habitable atmospheres. The combination of high EUV luminosity and frequent impacts may have driven the loss of most volatiles from primary terrestrial atmospheres in the solar system’s first few hundred Myr~\citep{Airapetian2020}, although the scenario for primary atmosphere retention/loss is less clear for rocky planets orbiting M dwarfs, and the long-term retention of atmospheres on M dwarf planets is currently in question~\citep[see, e.g.,][and Section \ref{sec:mdwarf}]{Kreidberg2019, Crossfield2022, Redfield2024}.  

\subsubsection{The EUV Evolution of Solar-analogs vs M dwarfs}

The EUV spectra of F, G, K, and M stars provide diagnostics of the stellar chromosphere through the corona, with line and continuum formation temperatures spanning roughly 10$^{4}$ - 10$^{7}$\,K~\citep{Forcada2011, France2016, France2022}. The EUV stellar spectrum in turn drives atmospheric photochemistry and numerous escape processes on orbiting planets, and is often combined with the stellar X-ray flux to make up the XUV (X-ray + EUV; 1~--~911~\AA) irradiance. We present here a brief summary of the evolution of this high-energy radiation from the T Tauri phase (age $<$ 10 Myr) to the oldest main sequence stars (age $>$ 10 Gyr), and highlight the role of potential stellar superflares on the youngest pre-main sequence solar-type stars.

\begin{figure}[h]
   \centering
   \includegraphics[scale=.35,clip,trim=0mm 0mm 0mm 7mm,angle=0]{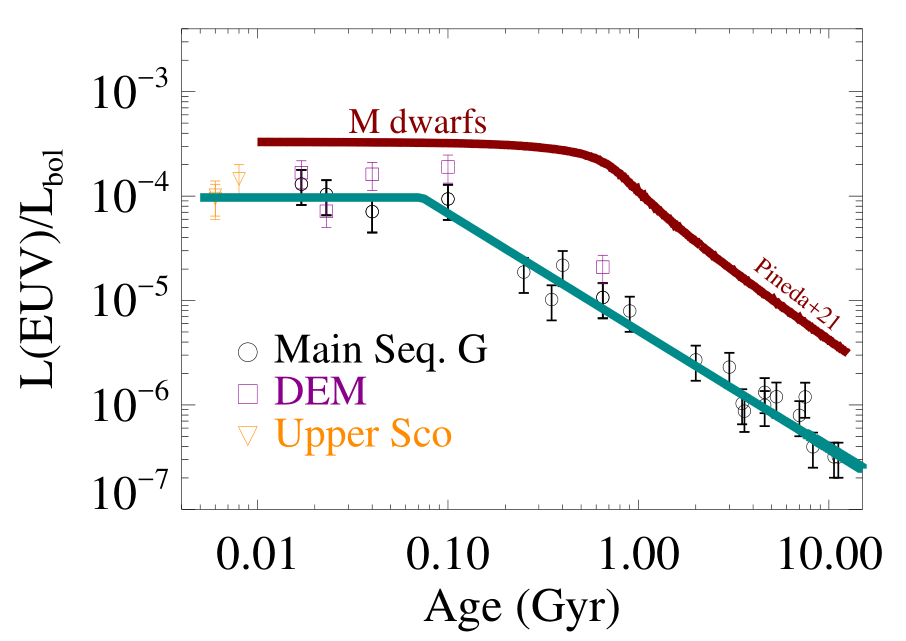}
   \figcaption{The fractional 90~--~360~\AA{} EUV activity level of solar analogs as a function of time.  The data are comprised of pre-main sequence solar analogs located in the Upper Scorpius star-forming region (\citealt{France2025}; orange triangles), the young Suns with available synthetic spectra in the literature (dark magenta open squares, e.g., \citealt{Duvvuri2025}), and fractional EUV luminosities derived from the N V-based scaling relations developed by (\citealt{France2018}; open black circles); early-M dwarf EUV activity evolution from~\cite{Pineda2021} is shown in brown.  The integrated $L({\rm EUV})/L_{\rm bol}$ area in the M dwarf EUV history is a factor of $\sim$10 higher than the solar case. \label{fig:activity}
   }
\end{figure}

As the community looks ahead to the discovery and characterization of Earth-Sun analogs with the Habitable Worlds Observatory (HWO; \citealt{Arney2026}), a better understanding of the EUV history of F, G, and K type stars becomes important for understanding the potential for these worlds to maintain habitable conditions.  Are rocky planets orbiting K and late G-type stars able to support long-lived atmospheres or do they follow the apparent fate of most M dwarf planets?  We require a better quantitative understanding of the cumulative high-energy inputs into exoplanetary atmospheres \citep{Claire2012, Luger2015} to empirically determine the location of the ``cosmic shoreline'' \citep[][see Section \ref{sec:shoreline}]{2017Zahnle}. Questions regarding whether K stars behave more like M stars or solar-type stars (see, e.g., \citealt{Yowell2022}) and which solar-type stars share a similar cumulative high-energy output (e.g., \citealt{Johnstone2021}) will help the community to identify the star-planet systems most conducive to long-term atmospheric stability and likely habitability. Underlying all of these questions is the high-energy photon and particle evolution of the star across its lifetime, from ages less than 10 Myr to approximately 10 Gyr. Stellar EUV photons dominate the energy input into the upper atmospheres of exoplanets orbiting main-sequence F, G, K, and M stars (e.g., \citealt{solomon2005, lammer2025, youngblood2025,youngblood2026}), and their time-integral defines the y-axis of the Cosmic Shoreline formulation~\citep{2017Zahnle}. Figure \ref{fig:activity} shows the evolution of EUV for solar-type stars compared to M dwarfs (see, e.g., \citealt{France2025}).   

The EUV activity-age diagram can be fit with a power-law of the form: 

\begin{equation}
L({\rm EUV})/L_{\rm bol} = \begin{cases} R_{\rm sat}, & t < t_{\rm break}  \\  R_{\rm sat} \times (t/t_{\rm break})^{\alpha},  &  t~\geq~t_{\rm break}  \end{cases} 
\end{equation}
where $R_{\rm sat}$ is the saturated activity level, $t$ is the age in Gyr, t$_{\rm break}$ is the breakpoint time (also in Gyr) where the EUV activity declines, and $\alpha$ is the power-law slope.  
%The input ages ($t$) and EUV activities (L(EUV)/L$_{bol}$) were fitted in linear units.   
The best fit parameters for the three model parameters are $R_{\rm sat}$ = 9.7 ($\pm$ 1.6)~$\times$~10$^{-5}$, $t_{\rm break}$ = 73 $\pm$ 16 Myr, and $\alpha$ = $-$1.12~$\pm$~0.06, as described in ~\cite{France2025}. Figure \ref{fig:activity} compares the solar EUV activity history with the equivalent curve for early M dwarfs from~\cite{Pineda2021}.  Several differences are immediately clear. First, the breakpoint time for the M dwarf activity is significantly later than for solar type stars ($\sim$~1 Gyr vs 75 Myr), as has been noted by numerous previous papers (e.g., \citealt{Loyd2021, Engle2024, 2025Pass}). Second, while there is scatter around the average value for both G- and M-type stars, the M dwarf EUV saturation level is approximately 0.5 dex higher. We find that early M dwarfs deposit a factor of $\sim$11 times more EUV energy relative to bolometric at a given orbital distance over the full 10 Myr~--~10 Gyr range.

\subsubsection{Stellar activity's impact on atmospheric escape observations}

Observations of escape in extrasolar systems involve the detection of excess absorption in the stellar Lyman-$\alpha$ (tracing H\,{\sc i}), He 10830 \AA\ (He\,{\sc i}), or other emission lines (metals -- species heavier than He). The interpretation of those observations relies on assumptions about the behavior of those emission lines over time \citep[e.g.,][]{Loyd2014} as well as the high-energy irradiation received by the planetary atmosphere. Stellar Lyman-$\alpha$ emission is often assumed to be relatively inactive, at least for M dwarfs \citep[e.g.,][]{Loyd2018}. \citet{Llama2015} used solar data to show that Lyman-$\alpha$ variability cannot account for the large extended transit depths of seminal planets (e.g., HD~189733\,b and GJ~436\,b), but the line may vary in magnitude and on timescales relevant to more compact exospheres \citep{Rockcliffe2025}. The stellar He 10830 \AA\ line, formed in the upper chromosphere, has been shown to trace stellar activity, particularly for young stars \citep{Krolikowski2024}. Other escape tracers --- H-$\alpha$, metal lines --- also trace stellar activity. This activity may either 1) vary the stellar emission line flux over the course of the transit light curve, or 2) indicate high levels of ionizing radiation that dissociate the transiting material (particularly impactful for Lyman-$\alpha$ transits; \citealt{owen_2023}), leading to non-detections in the observations. Several observations of escape were presented throughout the workshop. 

Sections~\ref{sec:obs_escape} and~\ref{sec:obs_secondary} summarize the status of observations of escape and secondary atmospheres. Stellar activity and variability remains a thorn in the side of interpreting these observations, potentially explaining non-detections and episodic detections. The consensus from the community is that good stellar out-of-transit baselines and XUV characterization are needed for accurate modeling and interpretation. Stellar baselines should be observations taken of the star as close to the transit as possible for as long as possible given programming constraints. Simultaneous observations of stellar lines that trace activity and which would not be expected in the planet's atmosphere provide the most accurate results. This would both inform and benefit from the design and development of future XUV-capable missions to observationally constrain stellar baselines and activity-driven variations. 

\subsubsection{Star--planet interactions}\label{sec:intro-spi}

The upper atmospheres of close-in exoplanets interact directly with surrounding stellar winds and large-scale magnetic fields, forming star--planet interaction (SPI) regions that control both the geometry of material escaping from the planet and its observational manifestation. SPIs may arise through a variety of physical channels, including magnetic coupling, tidal forces, stellar outflows, and radiative effects, whose relative importance depends on orbital separation and the stellar environment \citep{Vidotto2025SPI}.

\begin{figure}[t]
\centering
\includegraphics[width=0.49\textwidth]{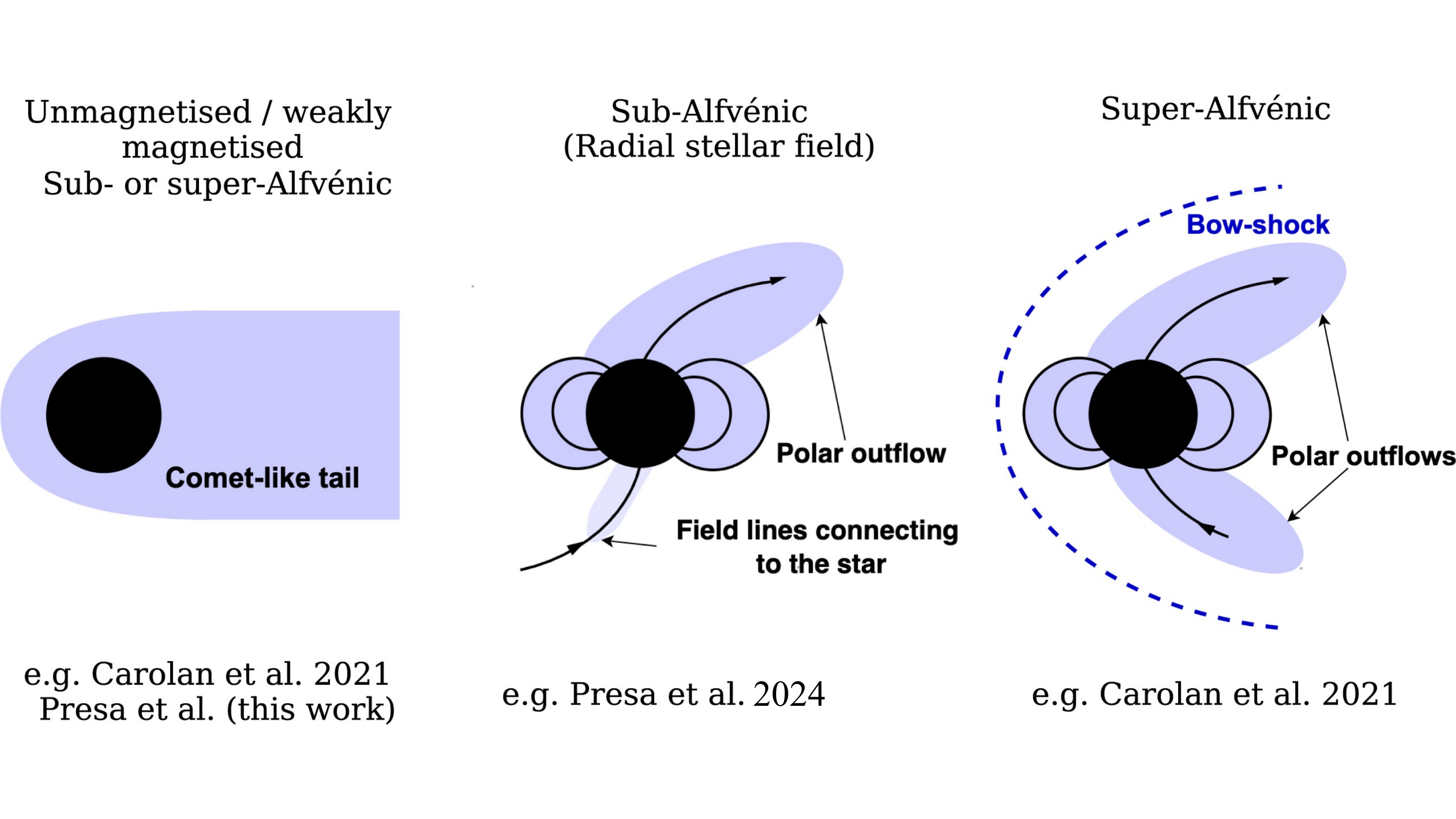}
\caption{
Schematic of the three main atmospheric escape dynamic structures. (Left) Unmagnetized or weakly magnetized planet. (Middle) Magnetized planet under a sub-Alfvénic interaction with the stellar wind. (Right) Magnetized planet under a super-Alfvénic interaction with the stellar wind. Adapted from \citet{Presa2024}.
}
\label{fig:spi_schematic}
\end{figure}

The large-scale structure of a stellar wind-driven SPI depends on whether the local stellar wind environment is sub-Alfvénic or super-Alfvénic, reflecting the balance between magnetic stresses and ram pressure \citep{Belenkaya2024}. Recent radiation-MHD simulations have shown that these regimes correspond to qualitatively distinct interaction topologies, ranging from comet-like tails and polar outflows to magnetospheric compression and bow-shock structures, depending on the degree of magnetic coupling between the planet and the stellar wind \citep{Presa2024}. A schematic overview of the distinct dynamical regimes expected under sub- and super-Alfvénic interactions is illustrated in Fig.~\ref{fig:spi_schematic}, highlighting how the large-scale flow topology and magnetospheric configuration differ across stellar-wind environments. In practice, different stellar spectral types preferentially occupy different regions of this parameter space, leading to systematic differences in the dominant interaction topology.

Around late-type F to K stars, hot and structured stellar coronae give rise to thermally driven, magnetized winds whose acceleration profiles and Alfvén radii govern both the efficiency of stellar magnetic braking and the local Alfvénic regime of star--planet interactions \citep{Pantolmos2017}. These stellar winds are typically slower and denser than those of earlier-type stars, allowing magnetic coupling or marginally super-Alfvénic interactions to persist over extended spatial scales. In such regimes, SPIs can produce extended and anisotropic flow structures from the planet, as suggested by observations of close-in hot Jupiters orbiting late-type hosts (e.g., WASP-12b: \citealt{Vidotto2010,Llama2011}; HD~189733b: \citealt{Llama2013,Kohl2018}; WASP-121b: \citealt{Czesla_2024}). As a result, transit asymmetries observed in UV in these systems are often associated with material downstream from the planet or extended interaction regions rather than compact dayside shocks.

Radiation pressure can also modify the dynamics of escaping gas and its observable signatures in the stellar Ly$\alpha$ line. \citet{Bourrier2013} showed that radiation pressure can explain the high velocities of neutral hydrogen observed around HD~209458\,b, whereas additional acceleration through charge exchange with stellar-wind protons is required to reproduce the high-velocity absorption around HD~189733\,b. For GJ~436\,b, the weaker radiation pressure partially counteracts stellar gravity, allowing an extended hydrogen exosphere to develop through radiative braking \citep{Bourrier2015}.

\section{Physics of atmospheric replenishment and retention} \label{sec:physics_replenishment}

Gas giant planets form from a large proportion of nebular gas that they retain to present day as their original ``primary" atmosphere. Rocky planets follow a different evolutionary pathway: after the loss of any accreted nebular atmosphere, they may develop ``secondary" atmospheres \citep{Kite.2020,Krissansen-Totton.2024} through processes such as impact delivery and devolatilization \citep{Tyburczy2001shockdevol,Daly2018waterdelivery}, as well as outgassing during early magma ocean phases and later volcanism \citep[e.g.,][]{Abe2011, Carlson2014, Schaefer2017, Gaillard2014, Lichtenberg2023, arora_thin_2025, thomas2025statistical, perez2025s}. Outgassing and volcanism therefore provide the fundamental source term that competes with sink terms like atmospheric escape and mineral sequestration through weathering in determining whether a planet can sustain a long-lived atmosphere \citep{schubert:1989,Gkouvelis2025}. Secondary atmospheres on rocky planets are primarily supplied through volcanic outgassing, which transfers volatiles from the interior to the surface over geological timescales. Outgassing fluxes can easily rival or exceed escape rates - for instance Earth volcanoes degas ~100 Tmol H$_2$O yr$^{-1}$ and ~10 Tmol CO$_2$ yr$^{-1}$ \citep{Catling.2017}, which implies ~7 Earth oceans and ~400 bar CO$_2$ degassed over Earth history, assuming constant degassing rates. Considering just the H$_2$O, this equals an outgassing rate of $5.7\times10^{7}$ g/s, more than making up Earth's atmospheric escape rate of about $3\times10^{3}$ g/s of hydrogen. Thus, studying outgassing processes in tandem with escape provides us with valuable insights into the evolution of rocky worlds.

\subsection{The process of volcanic outgassing}\label{sec:outgassing}

Broadly speaking, outgassing can encompass a variety of processes that transfer volatiles from the interior to the atmosphere, including metamorphic degassing \citep{Stewart.2026} and clathrate release from convecting hydrospheres \citep{Malysheva.2021agr}. Here, we focus on two processes most relevant to terrestrial planets: early magma ocean crystallization and later magmatic volcanism. Outgassing is expected to be most efficient during the early magma ocean stage of planetary evolution, when high interior temperatures after planet formation promote widespread melting of the mantle and crust. As mantle silicates begin to recrystallize, volatiles are preferentially excluded and forced to outgas, which can create a large secondary atmosphere \citep{elkins2008linked, Suer.2023}. At later times, outgassing may continue if the mantle partially melts, magma rises to the surface, and volatiles are released to the atmosphere. A sustained internal heat source is required to drive mantle melting and support this process over geologic timescales. In the Solar System, Earth's volcanic outgassing has been sustained by primordial energy from formation and differentiation and by radiogenic heating \citep{jaupart20077}, while Io, the most volcanically active place in the solar system, is sustained by tidal interactions with Jupiter \citep{Breuer.2022}.

A few key planetary properties strongly influence the rate and composition of gases released from volcanism. First, the composition of the volcanic gases is primarily set by the chemical composition of the mantle rocks from which the magma is formed. The magma properties set during magma formation include (1) the abundance of volatile elements like sulfur, hydrogen, carbon, and nitrogen in the magma, (2) the oxygen fugacity of the magma, which is the primary factor that determines chemical speciation in the gas, and (3) the abundance of refractory elements, like iron, which also impacts chemical speciation. The oxygen fugacity of the magma (i.e., the redox state) is the effective partial pressure of oxygen gas in equilibrium with the magma and describes the relative availability of oxygen as a bonding partner for cations, with larger (smaller) values corresponding to more oxidizing (reducing) conditions. It determines whether the volcanic gases are dominated by oxidized species such as CO$_2$ and H$_2$O or by more reduced species such as H$_2$ and CO \citep{ortenzi2020mantle, Wogan.2020, perez2025s}. Second, the rate of melt production in the mantle regulates the availability of volatile-rich material that can be transported to the surface. As described above, the melt production rate is strongly related to the internal heat flux. Third, the planetary surface pressure (i.e., due to an atmosphere or ocean) impacts the solubility of volatiles in the melt and therefore influences the composition of the volcanic gases  and the rate at which they are released \citep{Gaillard2014}. Extremely high surface pressures (e.g. due to thick hydrospheres, a surface water reservoir which may include both liquid and ice layers) may suppress melt production completely \citep[e.g.,][]{Noack.2016c7si, Kite.2018, Krissansen-Totton.2021}. Some of these internal properties can be inferred from measurements of a planet's mass and radius, but they are subject to significant degeneracies and uncertainties \citep{Dorn.2015}.

\subsubsection{The role of volcanic outgassing in atmospheric evolution}

Volatile supply from volcanic outgassing is subject to change during a rocky planet's lifetime. The redox state and composition of the magma changes as outgassing proceeds and volatiles are exported to the surface. These changes can be mitigated or further complicated if there are processes that recycle surface material to the interior, like plate tectonics. The internal heat flux changes as radioisotope decay proceeds and tidal interactions change. On one hand, the declining radiogenic heat flux will slow the melt production rate. On the other hand, heat supplied from tidal interactions is caused by orbital dynamics (e.g., eccentric orbits favor tidal heating), so a planet may experience phases of tidal heating as the orbital structure of the system changes. Finally, an evolving atmospheric pressure will impact the rate of outgassing and the composition of the gases. Ultimately, the composition of secondary atmospheres cannot be directly linked to formation conditions or present interior properties without accounting for these processes \citep{Brachmann2025}.

In a simple illustrative case, the evolution of a secondary atmosphere can be described as the balance between a source flux from volcanic outgassing (${F}_{\rm outgas}$) and a sink flux from atmospheric escape (${F}_{\rm escape}$). The mass of the atmosphere (${M}_{\rm atm}$) is then described as
\begin{equation}
\frac{dM_{\rm atm}}{dt} \approx {F}_{\rm outgas} - {F}_{\rm escape}.
\label{eq:dmdt_outgas}
\end{equation}
This simple framework demonstrates distinct evolutionary regimes. In escape-dominated regimes, where ${F}_{\rm escape} \gg {F}_{\rm outgas}$, outgassed material is rapidly removed and a long-lived atmosphere cannot be sustained. This scenario is expected to be common for highly irradiated planets, particularly those orbiting active M dwarfs, where high XUV fluxes may drive efficient hydrodynamic escape. In contrast, when ${F}_{\rm outgas} \gtrsim {F}_{\rm escape}$, a steady-state atmosphere may be established. The size of the steady-state atmosphere in this case is strongly impacted by how ${F}_{\rm escape}$ depends on atmospheric size and composition. As a star spins down and its ionizing luminosity declines, the dominant atmospheric escape mechanism may shift from rapid photoevaporation to a slower process such as stellar-wind erosion, potentially enabling atmospheric revival, particularly for super-Earths around inactive M dwarfs \citep{2025TaylorGJ357b}.

In reality, there are many additional terms in Equation \ref{eq:dmdt_outgas}. As described elsewhere in this work, ${F}_{\rm escape}$ includes many different escape mechanisms that have complex dependencies on the underlying atmospheric properties. There are also additional sources and sinks due to interaction with a planetary surface via, e.g., weathering, crustal oxidation, mineral deposition, and aqueous reactions \citep[e.g.,][]{Schaefer.2015, Barnes.2020, Krissansen-Totton.2022, perez2025s}.

\subsubsection{Current areas of study}

A key goal in defining the role of volcanic outgassing in shaping planetary atmospheres is to quantify the composition of volcanic gases and the rate at which they are supplied on a population and individual planet level. Two primary challenges are that (1) the volcanic outgassing rate on a planet cannot be directly measured at present and (2) the underlying parameters that determine volcanic outgassing are difficult to constrain. To the latter point, a planet's age and density can be estimated, but the space of possible interior properties given these constraints is highly degenerate. Stellar composition may also provide constraints on interior properties \citep[e.g.,][]{Liu.2023, Hinkel.2024}. Constraining interior properties from atmospheric observations is a promising avenue for progress, but the connection is complicated because many other processes may shape a planet's atmosphere. Progress in this area is frequently made by simulating volatile fluxes from volcanic outgassing and comparing the results to planetary observations in a variety of frameworks.

Volcanic outgassing is often implemented in models as a lower boundary condition that sets the initial atmospheric composition at the surface--atmosphere interface. In this approach, the gas phase is assumed to be in local thermochemical equilibrium with a volatile-rich melt prior to degassing, with the resulting composition depending on parameters such as magma volatile content, oxygen fugacity, and surface pressure \citep[e.g.,][]{Lodders1998,Schaefer2010,Gaillard2014,Schaefer2017}. The outgassed species then enter the atmosphere as a source term, while the vertical atmospheric structure is determined self-consistently by photochemistry, transport, and radiative processes. This highlights that while the interior controls the composition at the lower boundary, the observable atmosphere is a product of many other factors related to the planet's exterior.

\begin{figure}[h]
\centering
\includegraphics[scale=0.37, trim=5.3cm 0cm 6.8cm 0cm, clip]{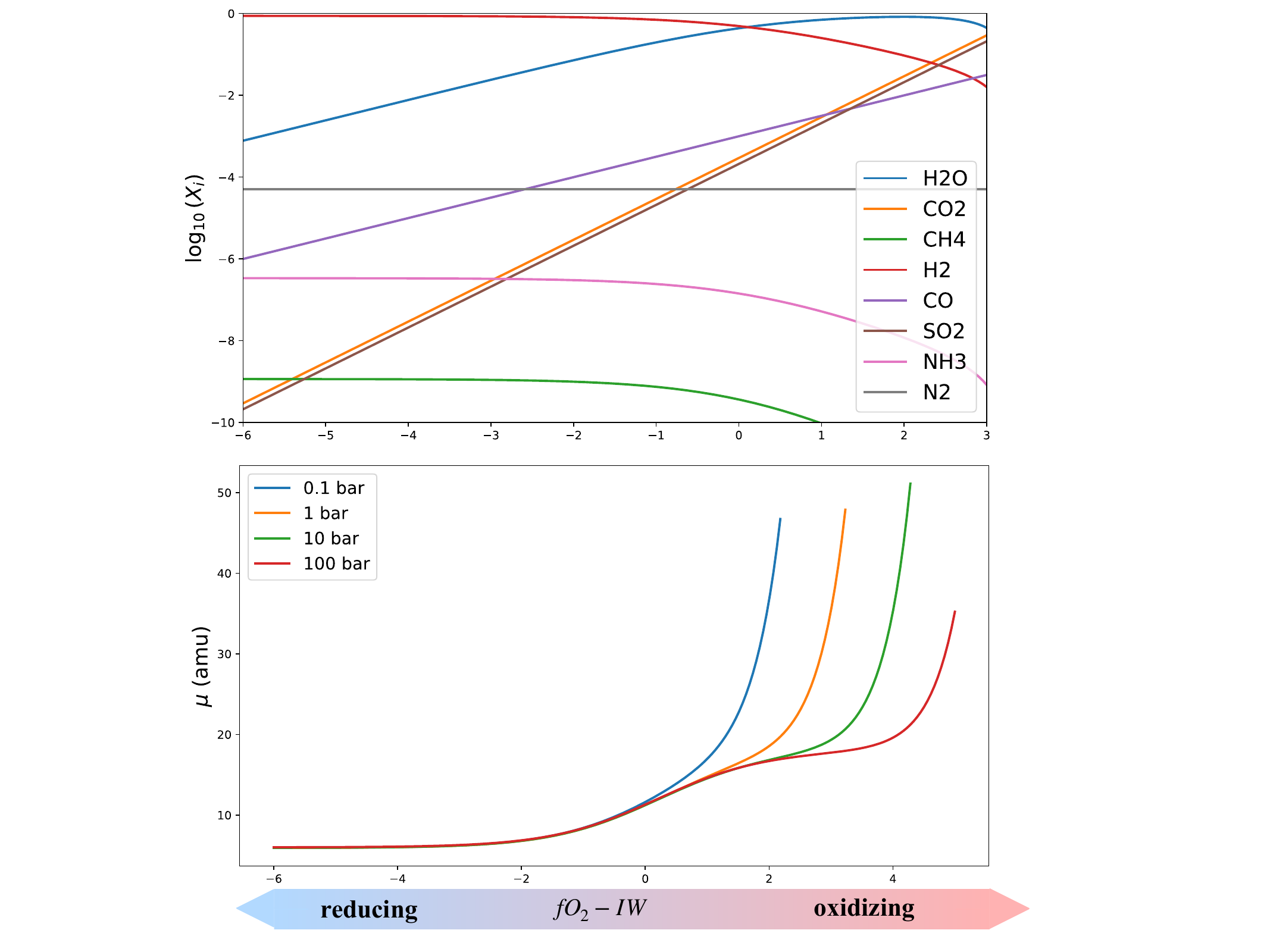}
\caption{Equilibrium composition of volcanic gases as a function of magma redox state. Both panels use oxygen fugacity relative to the iron--w\"ustite (IW) buffer, $\Delta\mathrm{IW}=\log_{10}(f_{\mathrm{O}_2}/f_{\mathrm{O}_2,\mathrm{IW}})$. \textit{Top.} Logarithmic volume mixing ratios, $\log_{10}X_i$, at $P=1\,\mathrm{bar}$. As oxygen fugacity increases, $\mathrm{H}_2$ gives way to $\mathrm{H}_2\mathrm{O}$ as the dominant species, while $\mathrm{CO}_2$ and $\mathrm{SO}_2$ become more abundant. \textit{Bottom.} Mean molecular weight $\mu$ of the outgassed gas at surface pressures of 0.1, 1, 10, and 100 bar. The curves nearly coincide at $\mu\simeq6\,\mathrm{amu}$ under strongly reducing conditions and diverge as $\mu$ rises under more oxidizing conditions. A higher $\mu$ in the atmosphere can inhibit hydrodynamic escape \citep{Gkouvelis2025}. All calculations use a melt temperature of $1600\,\mathrm{K}$, a graphite activity of $a_c=10^{-6}$, a sulfur fugacity offset of $\Delta\log f_{\mathrm{S}_2}=-8$, and a nitrogen partial pressure of $p_{\mathrm{N}_2}=5\times10^{-5}\,\mathrm{bar}$.}
\label{fig:outgassing}
\end{figure}

Simulating the composition of volcanic gases over a range of planetary conditions provides context for atmospheric observations (Figure~\ref{fig:outgassing}). Shown in the top panel of Fig.~\ref{fig:outgassing}, the composition of volcanic gases can change significantly as a function of magma oxygen fugacity. Although H$_2$ may be volcanically supplied from reducing magmas, secondary atmospheres are generally expected to be dominated by heavier molecules like CO$_2$ and H$_2$O that resist atmospheric escape. The upper panel of Fig.~\ref{fig:outgassing} shows that the outgassed mixture shifts from $\mathrm{H_2}$-rich to $\mathrm{H_2O}$-rich as magma oxygen fugacity increases, with $\mathrm{CO_2}$ and $\mathrm{SO_2}$ also becoming more abundant. As shown in the lower panel of Fig.~\ref{fig:outgassing}, the mean molecular weight of the outgassed gas rises from about $6\,\mathrm{amu}$ under strongly reducing conditions to several tens of amu under oxidizing conditions. Photochemistry and vertical transport determine how much of this compositional difference persists to the base of the outflow. At fixed temperature and gravity, a higher local mean molecular weight reduces the pressure scale height and lowers the isothermal sound speed ($u_{\rm s}\propto\mu^{-1/2}$). In an isothermal Parker wind, this moves the sonic point outward, potentially beyond the collisional region, where a transonic hydrodynamic outflow cannot be sustained \citep{Gkouvelis2025}. The physics and chemistry of volcanic degassing has been explored in several studies that show the importance of different planetary properties \citep[e.g.,][]{Gaillard2014, ortenzi2020mantle, Liggins.2022, Gkouvelis2025}. 

The key parameters that determine the supply rate and composition of volcanically supplied gases are poorly constrained and expected to vary systematically across the exoplanet population. For close-in rocky planets around M dwarfs, the intense and prolonged XUV irradiation presents a challenge for the accumulation of secondary atmospheres. Despite this, a suite of evolutionary models show how these planets may retain outgassed atmospheres under the right initial conditions \citep{Krissansen-Totton.2022, Wordsworth.2022, Cherubim.2025}. Estimates of present-day volcanic outgassing indicate that they may be able to support secondary atmospheres against escape, but it requires that the planets have relatively dry mantles with very high magma production rates despite their old age \citep{thomas2025statistical}. In contrast, more massive planets or those receiving lower irradiation may be able to retain atmospheres supplied by long-term outgassing because they may have higher internal heat fluxes and a more gravitationally-bound atmosphere. 

Observationally, highly irradiated rocky planets with elevated surface temperatures offer favorable conditions for atmospheric characterization, as higher temperatures increase atmospheric scale heights and thermal emission contrasts, partially compensating for the high mean molecular weight of secondary atmospheres \citep{Wordsworth.2022}. These effects are particularly advantageous for planets orbiting small stars, where transit and emission signals are enhanced. 

In this context, outgassing should be viewed as part of a coupled system linking planetary interiors, atmospheric chemistry, and stellar irradiation. Understanding this coupling is essential for interpreting current observations and for identifying the conditions under which secondary atmospheres can be sustained, providing a direct connection to the population-level trends discussed in the next section.

\subsection{The Cosmic Shoreline}\label{sec:shoreline}

\begin{figure}[h]
    \centering
    \includegraphics[width=0.95\linewidth]{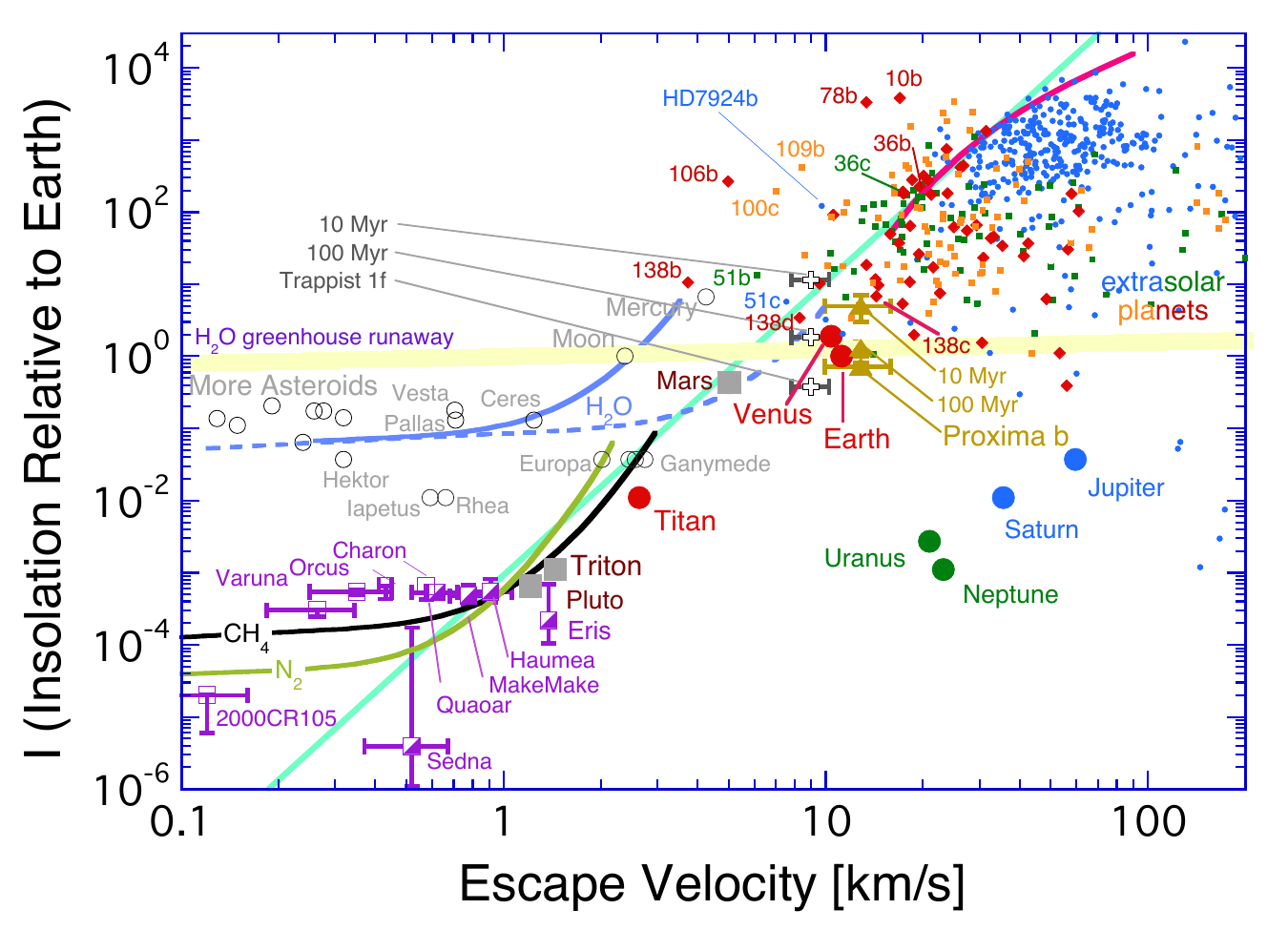}
    \caption{Cosmic shoreline identifying bodies that are more or less likely to retain atmospheres, as described in \citet{2017Zahnle}. Reproduced with permission, \copyright The American Astronomical Society.}
    \label{fig:shoreline_2017}
\end{figure}

The ``cosmic shoreline" was first proposed by \citet{Zahnle1998} as a dividing boundary between Solar System planets that have atmospheres and those that do not. Within the Solar System, planets with atmospheres separate neatly from airless bodies on a ``shoreline" where the insolation $I$ is proportional to $v_{\rm esc}^4$ \citep{Zanhle2013}, where $v_{\rm esc}$ is the escape velocity (see Figure \ref{fig:shoreline_2017}). This formulation suggests that atmospheric retention is governed by a competition between gravitational binding and external forcing from stellar irradiation. 

Exoplanets provide a new dimension to this picture, allowing access to mass and insolation regimes beyond those represented in our Solar System. Using the exoplanet population, \citet{2017Zahnle} sought both to extrapolate the $I\propto v_{\rm esc}^4$ cosmic shoreline and to reformulate it in a semi-empirical way by identifying alternative scaling-law trends proportional to powers of $v_{\rm esc}$. Among the trends explored was cumulative XUV irradiation, which drives hydrodynamic escape dependent on the history of the host star's XUV environment. When hydrodynamic escape is triggered, it is expected to dominate over other loss mechanisms. 

In the current era of atmospheric characterization for rocky exoplanets, the XUV cosmic shoreline has become an especially useful framework for guiding target selection. This is because the rocky planets most accessible to JWST are close-in planets around low-mass stars. These planets experience more intense and prolonged XUV irradiation, making them more susceptible to XUV-driven hydrodynamic escape. Given that these planets experience far higher XUV levels than anything represented in the Solar System, the cosmic shoreline paradigm must be extended to consider a broader diversity of planets and host stars. In recent years, a surge of both theoretical and observational advances has made it possible to revisit and refine this framework.

\subsubsection{Sources of uncertainty}

On the theoretical side, the first key source of uncertainty in the XUV shoreline is the stellar XUV environment itself (see Section~\ref{sec:activity} for details). Major uncertainties include: (1) the initial stellar rotation rate and its evolution thereafter \citep[e.g.][]{2015Tu}; (2) EUV extrapolation from observable proxies; (3) how the saturation timescale varies with stellar mass; and (4) the contribution of stellar flares and coronal mass ejections. Specifically for planets around mid-to-late M dwarfs, \citet{2025Pass} show that the canonical XUV scaling relation adopted by \citet{2017Zahnle} underestimates the historic XUV fluence by a factor of 2–3 once activity lifetimes, the pre-main-sequence phase, and energetic flares are appropriately considered. In addition, \citet{2025Amaral} find that, for the escape of primordial hydrogen envelopes from planets orbiting M dwarfs, stellar flares play a more significant role for habitable-zone planets than for more close-in planets, where quiescent XUV alone is strong enough to dominate escape. 

\begin{figure*}[ht]
    \centering
    \includegraphics[width=1.0\linewidth]{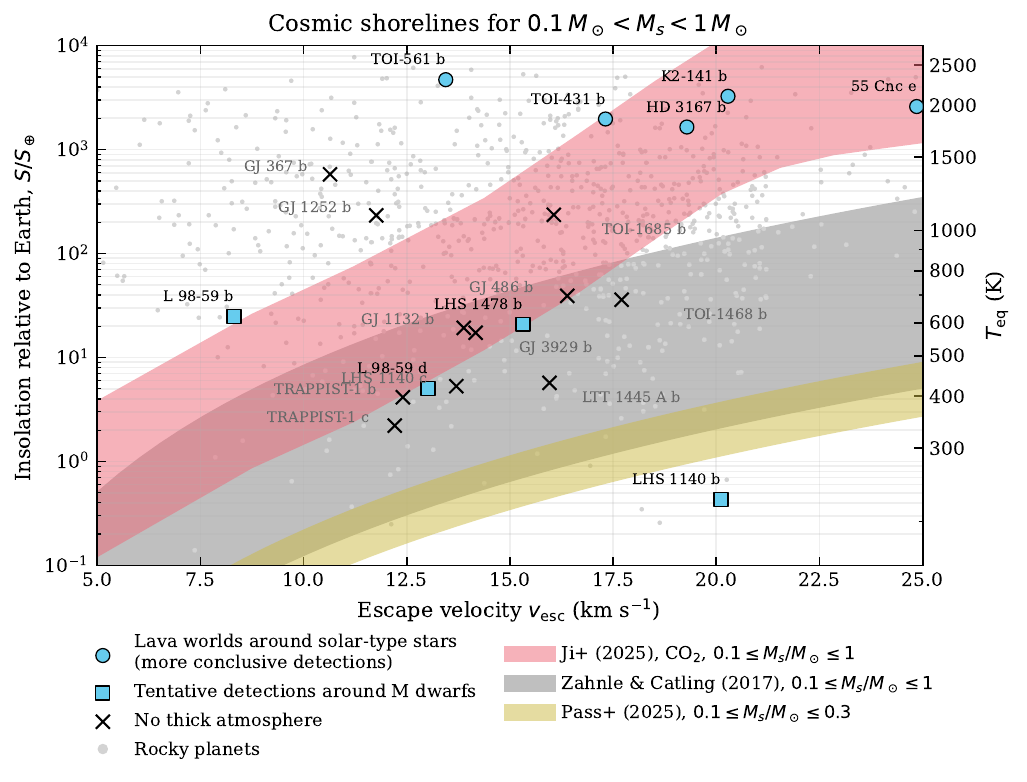}
    \caption{Rocky exoplanets with confirmed/tentative atmospheric detections or rejections relative to proposed cosmic shorelines, where planets above a given shaded region are expected to have lost their atmosphere and those below to have retained them. The gray shaded region represents the original XUV-driven shoreline from \cite{2017Zahnle}, with the cumulative XUV flux converted to bolometric for stellar mass ranging from $0.1~M_\odot$ (lower boundary) to $1~M_\odot$ (upper boundary), following their Equation (27). The yellow shading is based on Equation (10) of \cite{2025Pass}, using a refined cumulative XUV history and pre-main-sequence/flare corrections for M dwarfs with $0.1~M_\odot\leq M_*\leq 0.3 M_\odot$. The red shading represents a 90\% retention probability shoreline from \cite{2025Ji}, estimated from the hydrodynamic escape of the \ch{CO2} atmosphere, assuming an initial carbon inventory of 1 wt\% planetary mass. The y-axis shows bolometric insolation (left) and the corresponding equilibrium temperature (right) assuming zero albedo and full heat redistribution. There is a group of rocky planets with detected atmospheres that are very highly irradiated, in contradiction with the cosmic shoreline hypothesis.}
    \label{fig:cs}
\end{figure*}

Escape physics also introduce fundamental uncertainties into the cosmic shoreline (see Sections~\ref{sec:aeronomy} \& \ref{sec:makeup} for details). \citet{2025Ji} reconstruct the cosmic shoreline using time-integrated atmospheric loss prescribed from hydrodynamic escape models for secondary atmospheres. When adopting the \ch{CO2} escape rates from \citet{2009Tian}, stronger radiative cooling for more massive super-Earths decreases escape efficiency even more so than would be predicted from the original scaling law (Fig.~\ref{fig:cs}). More recent studies show that for \ch{N2}-dominated atmospheres, atomic line cooling is strong enough to create a thermostat in the upper atmosphere, suppressing escape and making it less dependent on XUV flux than in the energy-limited regime \citep{Nakayama_2022, Chatterjee&Pierrehumbert}. When escape rates from \citet{Chatterjee&Pierrehumbert} are adopted, the 50\% atmospheric survival shoreline can be pushed all the way to the tidal deformation limit, because atomic line cooling renders the escape rate nearly independent of XUV flux, caps the maximum atmospheric loss, and shifts the question of atmospheric survival to one of initial inventory and planetary age. These differences, however, reflect model assumptions rather than true compositional dependence, and so the different shorelines for \ch{CO2}- and \ch{N2}-dominated atmospheres in \cite{2025Ji} are model-dependent, not composition-dependent.

More comprehensive secondary-atmosphere hydrodynamic escape models that self-consistently account for relevant heating and cooling processes will be needed to better constrain how escape physics shapes the shoreline. Several efforts extending existing H/He atmosphere hydrodynamic models toward secondary atmospheres were presented at this workshop: \citet{2026Brain} introduce a new model for Mars-like \ch{CO2}-dominated atmospheres; \citet{Frelikh_2026} and \citet{taylor_2025} extend such models to steam atmospheres; and \citet{2025Broome} plan to incorporate full metal opacity grids.

\subsubsection{Observational context}

On the observational side, initial statistical investigations using exoplanet samples have been carried out \citep{2025Berta-Thompson, 2025Ih, 2025Meni-Gallardo}, though these efforts have been challenged in part by a dearth of atmospheric confirmations around rocky worlds. Combining JWST transmission and eclipse observations (GO 7073 and the Rocky Worlds DDT program) opens a path toward characterizing the cosmic shoreline through pressure limits rather than binary atmosphere detection or rejection (K.\ Stevenson \& K.\ Bennett, this workshop); even if the atmospheric pressure cannot be decisively measured, simply ruling out high atmospheric pressures can constrain the position of the shoreline. Indeed, such pressure-limiting observations have already revealed intriguing tensions with the predictions of the XUV cosmic shoreline. In particular, 5 out of 9 tentative atmosphere detections are lava worlds orbiting solar-like stars \citep{Zieba2022, Hu2024, Monaghan2025, Teske2025, Coy2026}, while the other more temperate, lower-XUV planets, such as TRAPPIST-1~b, c, d, and e \citep{Greene:2023, Zieba:2023, Radica2025, PiauletGhorayeb:2025,Espinoza2025, Glidden2025}, GJ~357~b \citep{Taylor2025, AdamsRedai2025}, LTT~1445~A~b \citep{Wachiraphan2025}, and GJ~3929~b\citep{Xue2025, Connors2026}, show no evidence of a thick atmosphere (Figure~\ref{fig:cs}). The sixth, LHS 1478~b, is a controversial detection, as the two observations from the program do not yield consistent results \citep{August2025}. The seventh is the detection of escaping He from the habitable-zone planet LHS~1140~b \citep{Cherubim2026}. The signal was absent in a second ground-based epoch, which may reflect variable stellar XUV flux \citep{Cherubim2026b}, and JWST NIRISS/SOSS transits show no helium absorption \citep{Bennett2026, Radica2026, Gressier2026}\footnote{These studies are recent developments and were not discussed during the workshop.}. The eighth and ninth planets are L~98-59~b and L~98-59~d, which orbit an M dwarf and whose \emph{JWST} transmission spectra suggest the presence of secondary atmospheres \citep{Banerjee2024, Gressier2024, BelloArufe2025}.

This pattern raises many open questions:
\begin{itemize}
    \item Is there a critical temperature or insolation above which atmospheres are again permitted?
    \item Do lava worlds operate under different atmospheric survival mechanisms?
    \item Does volatile inventory have a stellar-mass dependence?
    \item What is the role of outgassing in setting the position of the shoreline, as discussed in Section~\ref{sec:outgassing}?
\end{itemize}
For the first of these questions, \citet{Teske2025} suggest that the critical dayside irradiation temperature is $\sim$2000--2500~K, but the observational sample is still too small to be definitive. For the second question, a growing body of work examines whether lava worlds sustain atmospheres through mechanisms distinct from those on cooler rocky planets, such as outgassing from and exchange with a permanent magma ocean \citep{Schaefer2009,boukare:2025,nicholls_volatile-rich_2025,Nguyen2026, nguyen2026evolving, lichtenberg:2026}, while related work considers planets whose magma oceans have since solidified and can no longer outgas an atmosphere in the same way \citep{Krissansen-Totton.2022,schaefer:2016,perez2025s}.

Further efforts to survey rocky exoplanets for atmospheres will shed light on these mysteries, including the stellar mass dependence and the role of outgassing. In any case, these preliminary discoveries imply that there may be additional physical mechanisms governing the cosmic shoreline beyond the factors that have been considered to date. With that said, the effectiveness of cooling mechanisms and the ionospheric/exospheric structure of super-Earth atmospheres in highly energetic conditions has thus far received limited exploration \citep{2009Tian,Chatterjee&Pierrehumbert}. More comprehensive modeling would be highly informative to expectations of atmospheric detections in the Rocky Worlds DDT.

New discoveries of exoplanets in mass-insolation regimes not represented by Solar System objects have both enabled and required that we expand the cosmic shoreline beyond the $I\propto v_{esc}^4$ scaling law introduced by \citet{Zahnle1998}. These new discoveries have brought to light many limitations of the original cosmic shoreline model, in particular (1) uncertainty in the history and evolution of the stellar XUV environment for stars of different spectral types, (2) uncertainty in where and when different atmospheric heating and cooling mechanisms dominate, and (3) uncertainty in how these mechanisms are affected by planet mass, volatile inventory, and temperature. We have seen these limitations manifest in the detection of substantial atmospheres where the cosmic shoreline predicted there should be none. More comprehensive modeling of atmospheric heating, cooling, and mass loss mechanisms is needed to better inform our expectations of which exoplanets should and should not have atmospheres. In turn, atmospheric escape modeling efforts would benefit greatly not just from empirically charting the cosmic shoreline \textit{after} escape is said and done, but also by observing escape processes as they occur, which is detailed in the next section.

\section{Observations of escaping atmospheres} \label{sec:obs_escape}

Atmospheric escape has been observed both in the Solar System and in exoplanets. In this section, we describe the state of the art in these observations.

\subsection{Solar System planets}\label{sec:solarsystem}

Within the Solar System, the escape in the inner, rocky planets is dominated by Jeans and non-thermal processes, since they already lost their primary atmospheres and irradiation conditions are relatively mild. With much larger, hydrogen-dominated atmospheres, the giant planets of the Solar System undergo qualitatively different levels and classes of atmospheric escape.

\subsubsection{Terrestrial planets}

\paragraph{Mars}

Among the terrestrial planets in the Solar System, Mars stands out as a primary target for observations due to its relative proximity and its high atmospheric escape rate. Until recently, the workhorse instrument for the observations has been the Mars Atmosphere and Volatile Evolution (MAVEN) mission \citep{Jakosky2015b}. MAVEN had nine instruments that measure, in situ, the properties of Mars's upper atmosphere and the solar wind, which are in turn used to derive the composition and escape rates of the planet \citep[see Table 1 in][]{Jakosky2018}. 

Mars may have harbored surface liquid water in the past if it had one more bar of CO$_2$ in partial pressure \citep{Pollack1987}. Currently, it possesses a 6~mbar atmosphere. Key direct evidence for an extended history of long-term atmospheric loss and how it shapes the climate of Mars is discussed in \citet{Jakosky2017}. This study reported on MAVEN measurements of the $^{38}$Ar/$^{36}$Ar isotopic ratio, which indicated that $\sim$66\% of the Ar atoms were lost to space through pick-up ion sputtering. 

The total mass-loss rate for Mars in the present day is (2--3)$\times 10^3$~g\,s$^{-1}$ \citep{Jakosky2018}, which is inferred from the abundance of exospheric H\,{\sc i} atoms \citep{Feldman2011, Halekas2017}. In the case of Mars, H\,{\sc i} is lost through photodissociation of water followed by the Jeans escape of the atoms (see \citealt{Chaffin2015} for a description of Mars's H\,{\sc i} corona).

Interestingly, the escape rate of H\,{\sc i} on Mars does not correlate well with solar EUV radiation fluxes \citep[e.g.,][]{Chaffin2014, Bhattacharyya2015}, as it is diffusion limited instead of energy limited. Instead, there is evidence that H escape on Mars is enhanced by deep convection in dust storms \citep{Heavens2018}, which transports volatiles from the lower to the upper atmosphere. 

Other recent escape constraints from MAVEN include the escape of O particles from water photodissociation through ion acceleration \citep[e.g.,][]{Ergun2016}, a map of the spatial distribution of escaping O particles \citep{Brain2015}, particle loss due to sputtering by precipitating ions \citep[e.g.,][]{Leblanc2015, Wang2015}, and the escape of neutrals through photochemical models \citep[e.g.][]{Lillis2017}. The latter can also be observed more directly using ultraviolet facilities, such as \emph{HST} \citep[e.g.,][]{Clarke2014} and flyby instruments \citep[e.g., the Mariner missions;][]{Anderson1974}. Other active missions that are capable of observing escaping particles from this planet are the European Space Agency (ESA) mission Mars Express \citep{Bibring2004, Ramstad2015} and China's Tianwen-1 mission \citep{Wan2020}.

\paragraph{Venus}

Although Venus has been studied extensively, many questions remain open regarding its evolution; we refer the reader to the review article in \citet{Gillmann2022} for a detailed discussion on these open questions. With respect to atmospheric escape, there is evidence for strong fractionation in its atmosphere through measurements of its D/H ratio \citep{Donahue1982}, but the interpretation of this result is complicated by outgassing \citep{Grinspoon1993}. It is yet unclear whether Venus had liquid water on its surface, mostly because of its resurfacing events in its history \citep{Phillips1992, Kreslavsky2015}, but recent models suggest that it may have never been capable of sustaining condensed water \citep{Turbet2021}. 

Non-thermal escape is dominant on Venus and the main observable species there is O$^{+}$ \citep[see, e.g.,][]{Masunaga2019}. Some early measurements of atmospheric escape on Venus include those of the Pioneer Venus Orbiter (PVO) mission \citep{Colin1980}, which measured the electron density of the upper atmosphere and enabled the derivation of an escape \citep{Brace1987}. More recently, the Venus Express (VEX) mission revised these measurements and yielded a O$^{+}$ escape rate of $(3-6) \times 10^{24}$~s$^{-1}$, or 26.6 g/s \citep{Futaana2017}. Based on these measurements and assuming an evolving solar EUV flux, \citet{Persson2020} estimated that Venus lost a total of $0.02–0.6$~m of a global equivalent layer of water in its history, and concluded that the Venusian atmosphere was more water poor than previously assumed. The low water abundance on Venus is still one of the most important open questions for this planet.

\paragraph{Earth}

Earth has a hydrogen escape rate of about 3 kg/s \citep{catling:2009:sciam}, surprisingly comparable to the present day Martian escape rate, though this makes up a much smaller percentage of the total atmosphere on Earth compared to Mars. The processes of Earth's atmospheric escape are well characterized thanks to dense in-situ coverage and decades of space physics work \citep[e.g.,][]{Spitzer1949, Chamberlain1963, Hunten1974, Watson1981, Hunten1987}. 

The current main source of escaping H-bearing particles on Earth is the evaporation of water oceans, whose photodissociated ions and neutrals escape through thermal and non-thermal processes. Other important processes for the Earth besides Jeans escape are charge exchange of magnetically-trapped ions \citep{Gronoff2020} and ion outflows \citep{gunell2018}. 

The Earth's exosphere, fed by the escaping H atoms, extends to more than 38~R$_\oplus$ \citep{Kameda2017}, as inferred by data from the Proximate Object Close Flyby with Optical Navigation spacecraft (PROCYON), which observed the Earth's geocorona from a distance of 0.1~au. Importantly, \citet{Joshi2019} infer that the upper atmospheric H particle flux is nearly constant over approximately half a solar cycle, which suggests that the escape is limited by vertical diffusion and not energy deposition. The modern observational capabilities for Earth's upper atmospheric studies include missions like NASA's Magnetospheric Multiscale Mission \citep{Burch2016} and ESA's Cluster mission \citep{Credland1997, Dow2004}.

\subsubsection{Giant Planets}

The Solar System giant planets all share moderate surface gravities between Uranus' 8.87~$\rm ms^{-2}$ ($\log g_{\rm cgs}\approx2.9$) and Jupiter's 24.8~$\rm ms^{-2}$ ($\log g_{\rm cgs}\approx3.4$) \citep{jpl_phys_par}, similar to many gas-dominated exoplanets. However, the main difference between the Solar System planets and most commonly observed transiting exoplanets is in the level of irradiation, both bolometrically and at the short-wavelengths that drive atmospheric escape.

Jupiter and Saturn both have Jeans escape parameters, $\lambda_{\rm ex} = \lvert U(r) \rvert/k_BT(r)$ (where $U$ is a molecule's gravitational potential energy, $T$ is the temperature, and $k_B$ is the Boltzmann constant), of about $100-300$ \citep{Gronoff2020}, implying a gravitational potential energy that far exceeds the available thermal energy needed to drive hydrodynamic escape. Uranus and Neptune have about an order of magnitude lower $\lambda_{\rm ex}$, at about 34 and 48, respectively, which nonetheless indicates that the Solar System giant planets lose mass at a low rate. Therefore, while the Solar System giant planets are not in the hydrodynamic escape regime and have much lower escape rates compared to many exoplanets, they offer insight into other, more difficult-to-measure escape mechanisms in a situation where the planetary and stellar inputs are much better understood. The Solar System planets also offer insight into interactions between the upper atmosphere, planetary magnetospheres, and the solar wind -- interactions and fields that we are able to measure \textit{in situ}.

\paragraph{Jupiter \& Saturn}

Escape on both Jupiter and Saturn is expected to be very low. Their large escape velocities and magnetic fields protect them from any major mass loss. Additionally, species like $H_3^+$ act as strong radiative coolants in the thermosphere, mitigating thermal escape \citep{yelle:2004b}. As a result, there are very few measurements of active escape in Jupiter and Saturn. %Both planets, however, may have undergone phases of mass-loss during formation.

Saturn may be unique in the Solar System in that its total mass is actually thought to be \textit{increasing} over time rather than decreasing, thanks to in-fall from ring material. Measurements during the \textit{Cassini} Grand Finale suggest an accretion rate of 10$^7$ $\rm g~s^{-1}$ onto the mid-latitudes of the planet \citep{serigano:2022}. While atmospheric escape on Saturn is mostly negligible, the interaction between Saturn's magnetosphere and Saturn's moon Titan may enhance mass-loss on Titan \citep{cui:2011}. 

\paragraph{Uranus \& Neptune}

Voyager 2 remains the only \textit{in situ} exploration of the Uranus and Neptune systems. However, the data from those fly-bys remain essential for understanding the interaction between the planets and the stellar environment. For example, re-analysis of Voyager 2's data indicates that a magnetic bubble of high plasma density trapped in Uranus' magnetosphere (a ``plasmoid") may mediate the planet's mass-loss, determining Uranus' plasma mass-loss rate of $7\pm4$ $\rm g~s^{-1}$, which accounts for 15-55\% of the planet's entire mass-loss \citep{dibraccio:2019}. However, these escape rates may be sensitive to the highly-variable magnetosphere configuration \citep{jasinski:2025}, motivating future, long-term orbital characterization of Uranus and/or Neptune.

For Neptune, H and N have been detected in its magnetosphere, but the source is thought to be escape from Neptune's moon Triton \citep{summers:1991}. It is possible that, like Saturn, Neptune is overall gaining mass through accretion of this material rather than losing mass through escape. 

\subsection{Evaporating extrasolar planets}\label{sec:exoplanets}

The discovery of hot gas giant exoplanets orbiting close to their host stars enabled us to conduct observational surveys to detect ongoing atmospheric escape through the transmission spectroscopy technique. The main observables are escaping hydrogen, helium and metals.

\subsubsection{Hydrogen}

\begin{figure*}
    \centering
    \includegraphics[width=0.95\linewidth]{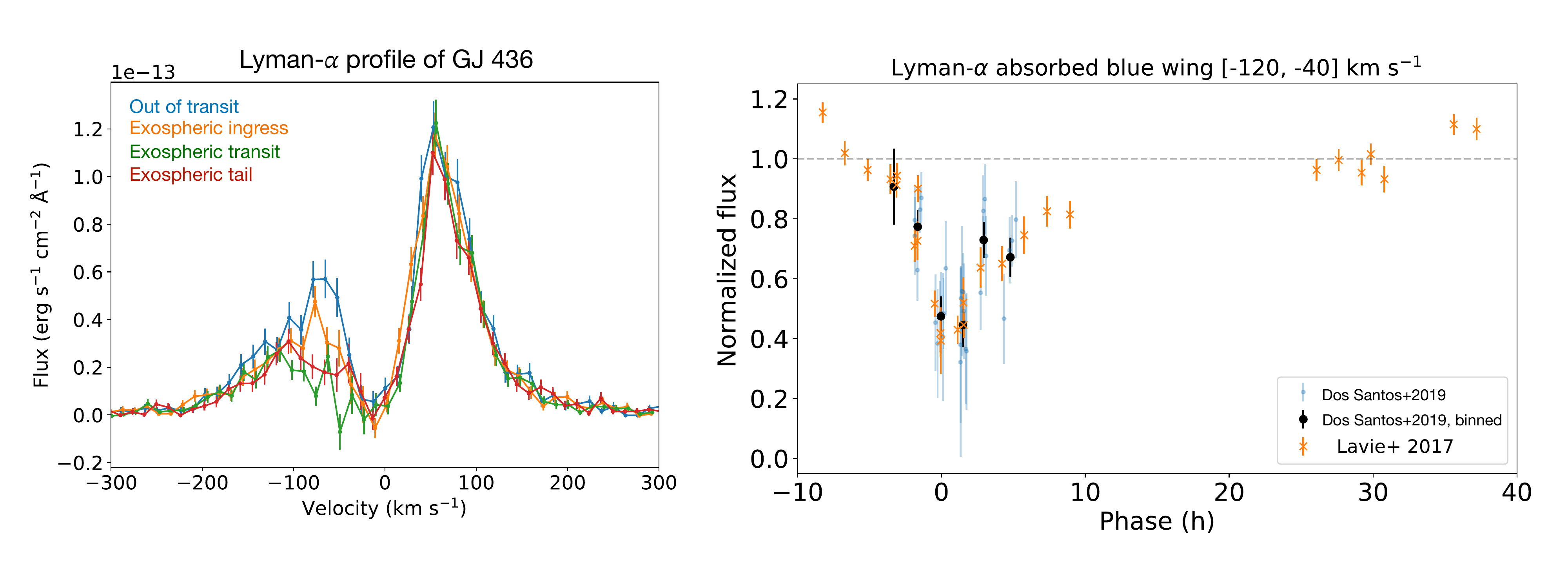}
    \caption{Lyman-$\alpha$ transit spectroscopy time-series observations of GJ~436b. {\it Left panel:} Lyman-$\alpha$ spectra showing absorption in the blue wing of the emission line. {\it Right panel:} Lyman-$\alpha$ blue wing light curve displaying a $\sim$50\% absorption during the planet's transit \citep[][reproduced with permission \copyright ESO]{DSantos2019b}.}
    \label{fig:lya_gj436}
\end{figure*}

The first detection of Lyman-$\alpha$ (hereafter Ly$\alpha$) was obtained for the transiting hot Jupiter HD\,209458\,b \citep{VidalMadjar2003} and laid the groundwork for the search of exoplanet outflows, but only a few additional detections have been achieved with this atmospheric tracer in the following 23 years \citep{DSantos2023_IAU}. The main advantage of Ly$\alpha$ observations is that transit depths are quite deep (e.g. 47\% in the case of GJ 436b; \citealt{Ehrenreich2015, Bourrier2015, Lavie2017, DSantos2019b}; see Figure \ref{fig:lya_gj436}). However, the Ly$\alpha$ line presents observational difficulties. Since the Earth's atmosphere absorbs UV photons, only the \emph{HST} is capable of observing it. More importantly, it is severely attenuated by the interstellar medium (ISM). Unless the system has an unusually large radial velocity relative to interstellar hydrogen, only the far wings of the line are visible, corresponding to outflow velocities of tens to hundreds of km\,s$^{-1}$. The absorption in the wings is currently thought to be a sensitive probe of (otherwise poorly-constrained) acceleration and confinement mechanisms (e.g. the stellar wind, radiation pressure, magnetic fields; \citealt{owen_2023}, \citealt{schreyer2024}). Therefore, while Ly$\alpha$ measurements may struggle to place strong constraints on planetary mass-loss rates, much can be learned about planetary outflow hydrodynamics within the star-planet environment. The multi-cycle treasury program STEL$\alpha$ (HST GO 17804, 17997, 18226; PIs Loyd \& Vissapragada) will soon constrain Ly$\alpha$ absorption in nearly 50 nearby systems, ensuring a rich observational dataset of Ly$\alpha$ detections and upper limits for comparison with models.

In addition, H$\alpha$ has also been detected in over a dozen systems. Most detections happen for planets around hot stars \citep[e.g.,][]{Yan2018, borsa2021, Yan2021, Seidel2025}. There are fewer interpretive frameworks for H$\alpha$ than metastable He, partly because Ly$\alpha$ radiative transfer is required \citep[e.g.,][]{huang_2017}. Balmer lines and, in rarer cases, Paschen lines are observed mostly in ultrahot Jupiters (UHJs), such as KELT-9b \citep{Yan2018, Wyttenbach2020, sanchez-lopez_detection_2022}, which help diagnose the upper atmospheric thermodynamics.

\subsubsection{Helium}

\begin{figure}[h]
    \centering
    \includegraphics[width=0.95\linewidth]{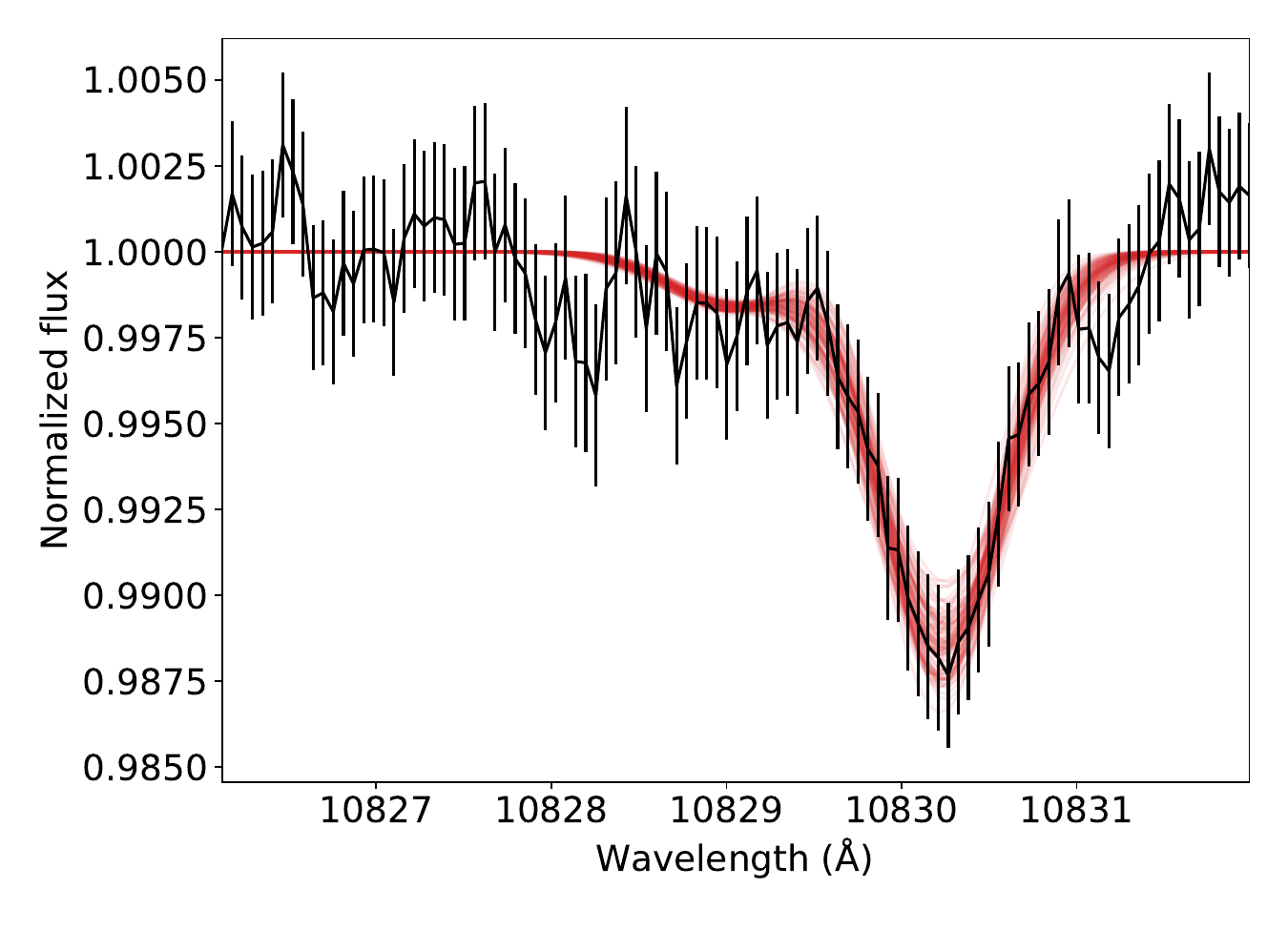}
    \caption{CARMENES transmission spectrum of HAT-P-11b showing an excess absorption of metastable He at 1.083~$\mu$m caused by the planet's escaping atmosphere \citep[black symbols;][]{Allart2018}. The red curves correspond to a family of isothermal Parker-wind models fit to the data \citep[][reproduced with permission \copyright ESO]{dosSantos:2022}.}
    \label{fig:he_obs}
\end{figure}

\begin{figure}[h]
    \centering
    \includegraphics[width=0.95\linewidth]{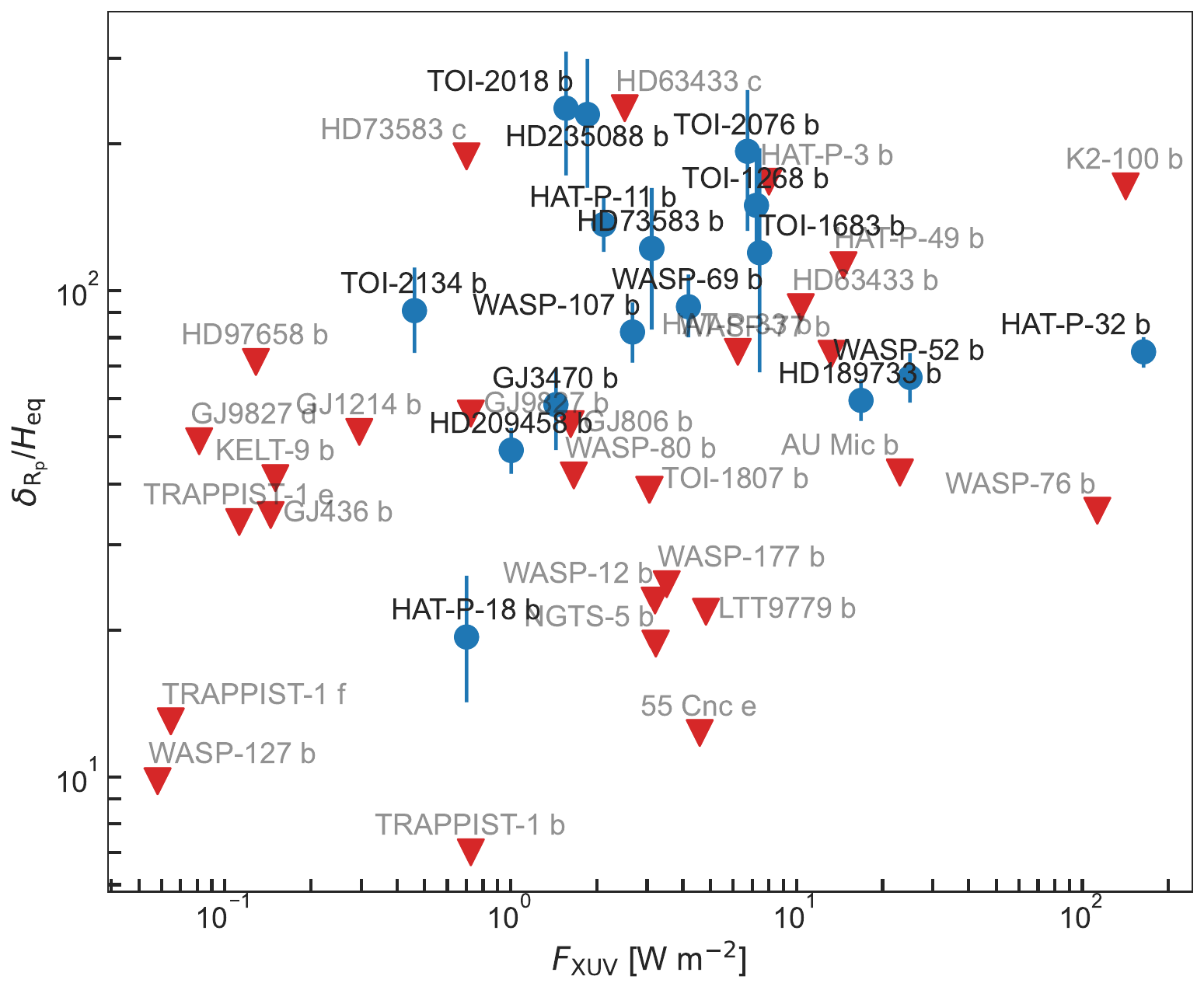}
    \caption{Metastable helium equivalent scale height (a measure of signal strength) relative to atmospheric scale height as a function of XUV irradiation for a sample of observed exoplanets \citep{OrellMiquel2024}. Blue symbols represent detections and red symbols represent the upper limits for non-detections.}
    \label{fig:he_pop}
\end{figure}

In gas giants and likely in sub-Neptunes, the second most abundant element is helium, whose triplet branch ground state is metastable and is the origin of a triplet of absorption lines around 1.083~$\mu$m. This strong triplet of lines was originally suggested as a tracer of atmospheric escape by \citet{Seager2000}, and was searched for in HD~209458b - but not detected - by \citealt{Moutou2003}. Many years later, the pioneering theoretical work of \cite{Oklopcic2018}, the first detection of escaping helium by \cite{Spake2018}, and its line profile characterization \citep{Allart2018, Nortmann2018} have led to the 1.083~$\mu$m triplet becoming the most prolific outflow tracer (see Figure \ref{fig:he_obs}). The most complete literature review of helium observations \citep{OrellMiquel2024} cataloged 17 detections and 52 upper limits (see Figure \ref{fig:he_pop}).  

Helium absorption is accessible to a wide range of instruments, having been detected with high-resolution spectrographs on large and medium telescopes (see table\,\ref{tab:HR_instrument_helium}), with space-based medium-resolution spectrographs (NIRISS on \emph{JWST}, WFC3 on \emph{HST}), and even with ultra-narrow-band photometry (WIRC on the Hale Telescope). It has been observed from a wide variety of planets (Figure \ref{fig:he_obs}), including UHJs (e.g. WASP-121b; \citealt{Czesla_2024}), hot Jupiters (e.g. HD 189733b; \citealt{Salz2018}), warm Neptunes (e.g. HAT-P-11b; \citealt{Allart2018}), and sub-Neptunes (e.g. TOI 1430b; \citealt{Zhang2023}). Multiple surveys have been undertaken using this tracer, including surveys focused on (ostensibly) mature gas giants \citep[e.g.,][]{Vissapragada2022, Allart_2023, Guilluy2023,Saidel2025, OrellMiquel2026} and young planets across a wide range of sizes \citep[e.g.,][]{Zhang2023, OrellMiquel2024, Alam2024}. The scale of these surveys has been increasing over time, and survey heterogeneity is certainly adding to the challenge of interpreting the growing body of measurements. 

\begin{table}[h]
    \centering
    \caption{List of ground-based telescopes and high resolution spectrographs used to study the helium triplet.}
    \label{tab:HR_instrument_helium}
    \begin{tabular}{l|l}
    \hline
         Telescope & Spectrograph\\
    \hline
    \hline
         3.5m CAHA & CARMENES \\
         Keck & NIRSPEC\\
         TNG & GIANO-B \\
         CFHT & SPIRou \\
         HET & HPF \\
         VLT & X-SHOOTER \\
         VLT & CRIRES+ \\
         3.6m ESO & NIRPS \\
         Magellan & WINERED \\
    \hline
    \end{tabular}
\end{table}

Helium observations have shed substantial light on the rate, type, and dynamics of mass loss as well as on the nature of the evaporating planets. For example, \cite{Zhang2023} inferred from a survey of escaping helium from sub-Neptunes that these planets must have at least some primordial atmosphere. Additionally, they can lose their entire envelopes within a few Gyr and the width of the signals is consistent with photoevaporation, but not with core-powered mass loss \citep[e.g.,][]{gupta_sculpting_2019}. Non-detections and tentative detections have also been informative. The relatively weak helium signals seen at the upper edge of the Neptune desert \citep{Vissapragada2022, Allart_2023, Guilluy2023} suggest that photoevaporation could be inefficient for gas giant planets, as expected from theory \citep{Ionov2018, Owen2018}.

Despite the large and growing library of helium observations, daunting interpretation challenges remain. There is increasing evidence that the helium signal is variable (e.g. \citealt{Guilluy_2020, spake_2021, orellmiquel2022, zhang_2022, levine_2024, Allart_2025a}), possibly due to variations in the star's unknown (and largely unmeasurable) EUV flux impacting both the star and planet helium line, making it difficult to disentangle the planetary helium signal from that of the star \citep[see, e.g.,][]{Cauley2018, Bourrier2020, Allan2025}. The helium signal is also expected to vary strongly with atmospheric metallicity due to the compressed atmospheric scale height and enhanced cooling. Both the outflow rate and the helium equivalent width are likely to be suppressed at high ($\gtrsim 100\times$ Solar) metallicities (e.g. \citealt{Zhang2022, linssen_2024, yoshida_2025}). Furthermore, recent theoretical efforts have highlighted the importance of other often-neglected physical processes \citep{Munoz2025a}, such as diffusive separation (e.g., \citealt{taylor_2025}, \citealt{SchulikOwen2025}, \citealt{GkouvelisPozuelos2026}), mean-molecular weight effects (e.g., \citealt{SaidelVissapragada2025}), molecular cooling (e.g., \citealt{yoshida_2025,Frelikh_2026}), magnetic fields \citep[e.g.,][]{schreyer2024}, 3D effects \citep[e.g.,][]{Nail2025}, and long tails extending well beyond the phase coverage of most observations (e.g., \citealt{Zhang_2023_hat-p-32b, Gully-Santiago_2024, allart_2025}). Even the physics of the helium atom is not a solved problem (see, e.g., the significant update to the state-transition rates of the triplet ground state in interactions with other, potentially molecular species in \citealt{SchulikOwen2025}, \citealt{taylor_2025} and \citealt{Munoz2025b}). 

Substantial observational and theoretical progress is needed to ascertain the robustness of inferences drawn from helium observations. Instruments with higher spectral resolving power, such as the VIPER spectrograph \citep{Leung2025}, can be used to constrain some of the often-neglected physical processes mentioned above \citep[e.g.,][]{Oklopcic2020, Nail2025}. Additionally, dedicated spectrographs for He observations, such as the NIGHT instrument \citep{Jentink2024}, will enable more efficient observational campaigns. On the theoretical side, self-consistent radiation-hydrodynamic models are generally unable to predict (as opposed to retrodict) the observed helium signals, although the observation that the energy-limited mass loss rate is strongly correlated with the helium equivalent width suggests we are understanding at least some of the relevant physics \citep{zhang_2023, OrellMiquel2024, SanzForcada2025, McCreery_2025, ballabio&owen2025, Saidel2025}.  Recent analytical work further suggests that the interpretation of strong transmission lines may become fundamentally limited once they enter a saturation regime, such that increasing atmospheric escape produces only weak changes in transit depth. Under these conditions, the inversion between the observed absorption and the atmospheric mass-loss rate becomes intrinsically non-unique \citep{Gkouvelis2026}.

Finally, it is important to keep in mind that the lack of helium detection through its metastable triplet does not necessarily indicate a lack of helium or of its escape in a planet's atmosphere, but that its metastable state might not be sufficiently populated to be detected.

\subsubsection{Metals}

Observations of escaping metals (species heavier than H and He) have been carried out systematically since the early 2000s (e.g., \citealt{VidalMadjar2004}). This technique consists of observing UV transmission spectra at moderate to high spectral resolution, where strong resonance lines of several abundant species -- such as C, N, O, Si, Mg, and Fe -- are accessible (e.g. \citealt{Linssen2023}). These lines probe the upper thermosphere and exosphere of irradiated planets, where heavy elements can be entrained in hydrodynamic outflows driven by high-energy stellar irradiation. Excess absorption in metal lines during transit has now been reported in a small but growing set of exoplanets, including canonical hot gas giants such as HD~209458b, WASP-12b, WASP-121b, and KELT-9b \citep{VidalMadjar2013, Bourrier2014, Fossati2010, Sing2019, Baldwin2026}, as well as the sub-Neptunes $\pi$~Men~c \citep{GMunoz2021} and HAT-P-11b \citep{BJaffel2022}. In contrast to Ly$\alpha$ and metastable He, metal lines are sensitive not only to the bulk outflow but also to ionization balance, radiative acceleration, and thermospheric chemistry. As a result, they offer constraints on the structure of the thermosphere-exosphere transition, the exobase altitude, and the degree to which heavy species remain collisionally coupled to the escaping H/He flow. Furthermore, they present little to no absorption by the ISM, allowing the observer to detect photons in the core of the line and study escape closer to wind-launching conditions than Ly$\alpha$.

The main appeal of metals as escape tracers is that different ions and excitation states respond differently to the local radiation field and thermodynamic structure. For example, the relative behavior of Mg~I and Mg~II in HD~209458b has been used to constrain the ionization environment and the altitude of the escaping layer (\citealt{VidalMadjar2013, Bourrier2014}). More broadly, theoretical models have identified additional UV-to-optical transitions, including C~III $\lambda$977~\AA, Si~II $\lambda$ 1264~\AA, and Si~III $\lambda$ 1206~\AA, that may provide complementary diagnostics of atmospheric escape, but have not yet been widely established observationally (\citealt{Linssen2023}). This is in part because these signals are challenging to detect with current UV instruments, as discussed below. Measurements of multiple species and ionization states could help constrain the physical conditions and composition of atmospheric outflows, although the accessibility and diagnostic value of individual transitions depend strongly on the planetary and stellar environment.

Refractory species that have not condensed out can dominate the short-wavelength transmission spectrum, and the degree of condensate rainout can strongly reshape the observed NUV/blue-optical slope. \citet{Lothringer2020} showed theoretically that Fe~I/II, Ti~I, Ni~I, Ca~I/II, SiO, and even trace species such as Cr~I and Mn~I can generate substantial opacity in the NUV, and that simple spectral indices may in principle diagnose the effects of rainout. This picture has since gained observational support from observations of WASP-178b, whose NUV spectrum is consistent with gaseous refractory species including silicon- and magnesium-bearing precursors to silicate condensation \citep{Lothringer2022}. More recently, the combination of HST UV data with JWST IR spectroscopy for the same planet showed that meaningful abundance constraints require the simultaneous consideration of refractory and volatile species, thermal dissociation, and the possibility of rock-enriched compositions (\citealt{Lothringer2025}).

Observational challenges due to programmatic and instrumental realities also affect UV datasets. UV metal lines require space-based data, and at present \textit{HST}/STIS and \textit{HST}/COS remain the only practical facilities for most of this work. The host stars themselves are often variable in the same chromospheric and transition-region lines used as planetary diagnostics, so transit baselines, repeat visits, and contemporaneous stellar monitoring are essential. The GJ~436b PanCET campaign is a particularly clear demonstration: an extensive COS program found a stable Ly$\alpha$ escape signal but no convincing evidence for associated metal-ion absorption, while also showing that stellar activity modulations must be modeled carefully before weak metal signals can be trusted (\citealt{DSantos2019b}). Similar lessons emerge from other UV studies and non-detections, including systems where one visit appears to dominate the putative signal or where stellar contamination remains difficult to exclude (\citealt{dosSantos2021,Feinstein2024}). In practice, temporal coverage, stellar baseline characterization, and visit-to-visit repeatability are central to the measurement.

\subsubsection{Star-planet interactions in A-type systems}

In A-type systems, magnetic braking is unlikely to dominate orbital evolution in most cases, as persistently magnetized stellar winds are not generally expected \citep{Beyer2024}. As a result, interpretations of stellar wind-driven SPIs in A-type systems are less entangled with long-term stellar angular-momentum loss, allowing local interaction physics to be examined with fewer evolutionary degeneracies.

\begin{figure}[h]
\centering
\includegraphics[width=0.4\textwidth]{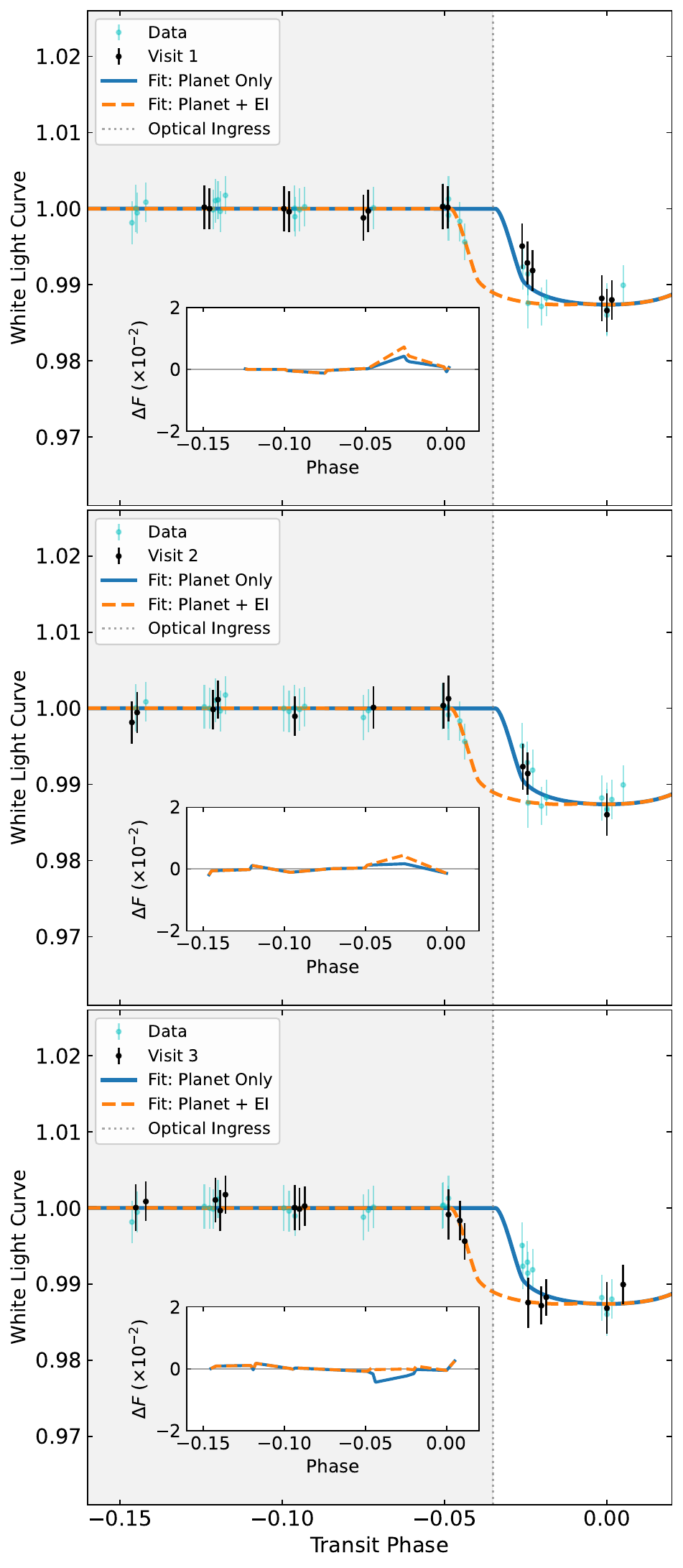}
\caption{
The The Colorado Ultraviolet Transit Experiment (CUTE) SmallSat mission observed WASP-189b NUV transit light curves illustrating how a phase-shifted early-ingress component (orange dashed curve) can be tested against a nominal planet-only transit model (blue solid curve) across multiple visits. The insets show the corresponding residuals, $\Delta F$, relative to each model. The EI model is constructed as the pointwise minimum of the base transit and a phase-shifted replica, providing a diagnostic test for the presence of an earlier ingress. Early-ingress signatures, when present, may appear only in specific epochs, consistent with geometry- or regime-dependent SPI conditions. Adapted from \citep{Duann2025}.
}
\label{fig:nuvei}
\end{figure}

Within this context, planets orbiting A-type stars may be embedded in fast, often more radial stellar-wind environments, which can plausibly lead to strong compression at the planetary dayside under appropriate interaction conditions \citep{Duann2025}. Such environments favor the formation of magnetospheric compression regions close to the planet and, when the wind--magnetosphere pressure balance allows, bow shocks or dense pileup structures upstream of the magnetopause. However, the presence of a shock or compression alone does not guarantee detectability: the post-compression plasma is initially hot and tenuous, and measurable absorption in the NUV arises only when radiative cooling can compete with or exceed advection through the interaction region \citep{Alexander2015}. In this framework, the NUV early-ingress signature observed in the A-type system WASP-189b illustrates how fast stellar winds can sustain downstream bow-shock or pileup structures, while detectable NUV absorption emerges episodically during phases when the shock crossing time becomes comparable to or longer than the cooling time, allowing cooled plasma to accumulate ahead of the planet. Fig.~\ref{fig:nuvei} shows how such early-ingress components are tested observationally against a nominal planet-only transit model across multiple visits.

\subsubsection{Stellar Photospheric Contamination}

A fraction of the escaping gas may remain gravitationally bound to the system and accrete onto the host star, gradually altering its surface composition through what is known as stellar photospheric contamination \citep{Jermyn2018, McCann2019, Kama2023}. Accretion of circumstellar or planetary material is known to modify stellar surface abundances in young systems, producing refractory depletion or enrichment signatures linked to dust trapping and planet formation \citep{Hoppe2020, Borthakur2025, Kunitomo2018, Micolta2023, Micolta2024}. Similar processes may operate in close-in star-planet systems experiencing long-period atmospheric escape. For A-F type stars, the outer convection zones are shallow, so even modest accreted masses can produce measurable abundance changes. If a total accreted mass rate $\dot{M}$ is mixed into a stellar surface layer of mass $M_{\mathrm{mix}}$, the photospheric contamination fraction may be approximated as
\begin{equation}
f_{\mathrm{ph}} \approx
\frac{\dot{M}}{M_{\mathrm{mix}}} \left( \frac{h^2}{D_{\mathrm{mix}}}\right),
\label{eq:photospheric fraction}
\end{equation}
where $h$ is the pressure scale height and  $D_{mix}$ is the position-dependent diffusivity produced by several mechanisms, such as microscopic diffusivity, rotational mixing, convection and thermocline mixing \citep{Jermyn2018}. This demonstrates that sustained escape at rates typical of UHJs may generate detectable stellar abundance signatures over Myr timescales.

Beyond thermal escape, individual species may experience additional acceleration from stellar radiation pressure. The balance between radiation pressure and stellar gravity can be expressed through the $\beta$-ratio,

\begin{eqnarray}
    \beta = \frac{F_{\text{rad}}}{F_{\text{grav}}} = \frac{1}{8 \pi c^2}  \frac{r^2}{G M m} \sum_{\text{j<k}} \frac{g_{\text{k}}}{g_{\text{j}}} A_{\text{kj}} \lambda_{\text{jk}}^4 \Phi_{\lambda} \, ,
    \label{eq:beta}
\end{eqnarray}
where $c$ is the speed of light; $k$ and $j$ label the upper and lower atomic levels; $g_{j,k}$ are their statistical weights; $A_{kj}$ is the spontaneous emission for the $k \rightarrow j$ transition; $\lambda_{jk}$ is the transition wavelength; and $ \Phi_{\lambda}$ is the emergent stellar flux density at line center, scaled to the atom's distance $r$. If $\beta > 1$, then radiative escape occurs \citep{Fernandez2006}. Here, $\Phi_{\lambda}$ is the incident stellar spectral flux per unit wavelength evaluated at the transition wavelength. This expression assumes that the stellar spectral flux is approximately constant across the absorbing atomic line profile; the wavelength-integrated absorption cross-section is already incorporated through the Einstein coefficient and wavelength-dependent factor.

Because hydrodynamic escape and radiation pressure operate in a chemically selective manner, the accreted material is expected to be fractionated rather than representative of the bulk planetary composition. The stellar photosphere may thus preserve a chemical imprint of the escaping upper atmosphere. Stellar abundance anomalies do not require favorable transit geometries and can be measured with high precision using established stellar spectroscopy techniques, making this method a powerful complement to transmission and emission spectroscopy.

\begin{figure}[h]
\centering
\includegraphics[width=0.49\textwidth]{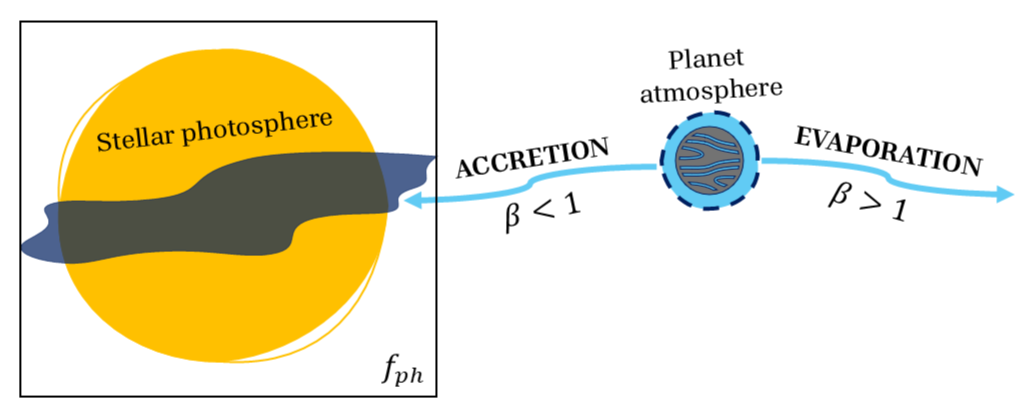}
\caption{Schematic illustration of chemically selective atmospheric escape and stellar accretion in ultrahot Jupiter systems. Species with $\beta > 1$ experience radiative acceleration and escape the system, while material with $\beta < 1$ remains gravitationally bound and may accrete onto the stellar photosphere. Sustained accretion can modify the composition of the stellar surface layer, producing a measurable photospheric contamination fraction $f_{\mathrm{ph}}$. Adapted from \citep{Lehtmets2026}.}
\label{fig:beta_schematic}
\end{figure}

Although not necessarily considered a photospheric contamination, escaping gas may form circumstellar tori around close-in exoplanet systems. \citet{Schreyer2026} investigated the observability of such features and infer that excess absorption in the Ca\,{\sc ii}~H\&K and He~2$^3$S lines may be identified by comparison with field stars without a close-in companion. Previous studies of the WASP-12 system have suggested the presence of such a feature based on \emph{HST} observations \citep{Fossati2013}.

\section{Observations of atmospheres in small exoplanets} \label{sec:obs_secondary}

Observing an atmosphere on a small exoplanet requires observing 1) the wavelength-dependent transit depth via transmission spectroscopy, 2) the wavelength-dependent dayside planetary flux via emission spectroscopy, or 3) evidence of atmospheric heat redistribution via photometric eclipse or phase curve measurements. Although these techniques are routinely applied to giant transiting exoplanets, the atmospheres of smaller, sub-Jovian worlds have signals that are comparable to the noise level of state-of-the-art instruments, making them significantly more challenging to observe.

\subsection{M-dwarf planetary systems}\label{sec:mdwarf}

In light of our current understanding of the physics of atmospheric escape and replenishment, can rocky planets orbiting M dwarfs retain their atmospheres, and if so, can we detect them? \textit{JWST} has been revolutionary in our attempts to determine whether atmospheres are present on these worlds, but significant challenges remain. In spite of extensive effort on the most optimal targets including TRAPIST-1b \citep{Greene:2023,Lim2023,Ih:2023, Ducrot:2025,Gillon2025}, TRAPPIST-1c \citep{Zieba:2023,Lincowski:2023,Radica2025,Gillon2025}, TRAPPIST-1d \citep{PiauletGhorayeb:2025}, TRAPPIST-1~e \citep[][]{Espinoza2025, Glidden2025, Allen2026}, GJ~357~b \citep{Taylor2025, AdamsRedai2025}, and LTT~1445A~b \citep{Wachiraphan2025, Batalha2026}, to date there has not been a single confident detection of a secondary atmosphere around an M dwarf rocky planet, with most results pointing towards bare-rock planets or tenuous atmospheres below our detection limits. As described in Section~\ref{sec:shoreline}, tentative evidence exists on L-98-59~b \citep{BelloArufe2025}, L-98-59~d \citep{Banerjee2024, Gressier2024}, LHS 1478~b \citep{August2025}, and LHS~1140~b \citep{Damiano2024, Cadieux2024}, but these have yet to be verified\footnote{\footnotesize{Tentative evidence also exists for 55~Cnc~e \citep[e.g., ][]{Hu2024}, K2-141b \citep{Zieba2022}, and TOI-561~b \citep{Teske2025}, which orbit more solar-type stars.}}. 

\subsubsection{Transmission spectroscopy} 

Transmission spectroscopy is the most historically common of these techniques, but it poses its own share of challenges \citep{Gkouvelis2026a}. Due to the expected small scale heights of any secondary atmospheres on rocky planets, particularly for CO$_{2}$-dominated atmospheres, the transmission signal size is extremely small, only 5-10 ppm. From a technical standpoint, there is no reason to suspect that this precision is below \textit{JWST}'s noise floor, but it would require on the order of tens of transits to achieve. However, spectral contamination from host star active regions imprints features on the transmission spectrum itself comparable to or much larger than expected planetary features, presenting a much more challenging obstacle (e.g., \citealt{Pont2008, Sing2011, Rackham2018}).

Traditional approaches to overcome this obstacle have included emphasizing broad wavelength coverage to break the degeneracy between planetary features and stellar contamination \citep{Moran2023} and stacking multiple transits \citep[although it is unclear how robust this strategy is in the face of a time-variable star,][]{Bennett2025}. A new avenue of exploration is to observe multiple planets in the same system and use one (presumably bare rock) planet to ``normalize" the spectra, as the stellar inhomogeneities will be ubiquitous across all planetary spectra in the same system \citep{Rathcke2025, Allen2026}.

\subsubsection{Secondary eclipses} 

A complementary approach to transmission spectroscopy is emission photometry and spectroscopy, in which an atmosphere is inferred from the planet's dayside thermal emission either through the measurement of spectral features from atmospheric gases with spectroscopy \citep[e.g.,][]{charbonneau:2008} or from a colder-than-expected dayside with photometry due to atmospheric heat recirculation \citep{Kreidberg2019}. In the JWST era, we can access the thermal emission of a sample of M dwarf rocky planets for the first time. Because the signal is optimized at longer wavelengths, the JWST/MIRI instrument (covering 5--25 $\mu$m) has become the workhorse of these measurements. Despite the smaller signals of secondary eclipse observations relative to transmission, observing outgoing long-wave radiation at a viewing angle normal to the planetary surface allows for constraints on both the composition and temperature structure of an atmosphere. Another distinctive advantage of secondary eclipse observations is that it is less susceptible to spectral contamination from the host star, unlike transmission spectroscopy.

There are, however, significant challenges in scheduling and interpreting observations of M dwarf rocky planets in secondary eclipse. These planets were detected in transit; depending on the orbital period, eccentricity, and argument of periastron, it is not certain when exactly the secondary eclipse will occur relative to the transit time. Generally, the longer the planetary period, the more poorly constrained the parameters that govern the orbital shape and orientation, and the bigger the uncertainty in the secondary eclipse time grows. Planets with longer orbital periods are also less likely a priori to have zero eccentricity orbits, as the tidal locking time scales with semi-major axis as $a^{6}$. For many of the smallest M dwarf planets, a lightcurve with no evidence of a secondary eclipse feature can be interpreted as evidence for the presence of a substantial atmosphere (which decreases the eclipse depth) or a missed eclipse resulting from a poorly estimated orbital eccentricity.

Even if one can make a confident detection of a secondary eclipse, the secondary eclipse depth depends on two sets of stellar parameters: the stellar radius (generally well-constrained through the distance-luminosity relation in the Gaia era) and a stellar model. Model stellar spectra for mid- to late-M dwarfs are known to deviate from measurements by as much as 100 ppm in the case of an M8 \citep{Fauchez2025}. Improvements to stellar spectral grids that reach down to M dwarf temperatures and account for their complex set of absorption lines are key \citep{Iyer2023,Iyer2026}. Interpretations of secondary eclipse data may therefore require careful global fits to planetary parameters and stellar spectral energy distributions in order to claim the presence or absence of an atmosphere \citep[e.g.,][]{WeinerMansfield2024, Xue2024}. 

\subsubsection{Observational outcomes}

Despite the caveats in interpretation of secondary eclipses, they remain a powerful scientific tool in the search for atmospheres on M dwarf rocky planets. Larger observational programs such as the Hot Rocks Survey \citep[GO 3730;][]{August2025,MeierValdes2025,Fortune2025,Allen2025} and the Rocky Worlds Director's Discretionary Time (DDT) program\footnote{\href{https://rockyworlds.stsci.edu/}{rockyworlds.stsci.edu}}, along with many smaller JWST GO programs, are providing the data to begin answering the question of how the cosmic shoreline trend applies to M dwarf rocky systems. At the same time, ensemble analyses are hunting for trends in the small sample, low signal-to-noise results \citep[e.g.,][]{Coy2025, 2025Ih, Lin2026}. 

Most worlds observed in GO programs fall on the ``airless'' side of the Cosmic Shoreline, due to the lower observational cost of observing hotter planets orbiting closer to their host stars. Cooler worlds orbiting farther from their stars are more likely to retain atmospheres from purely thermodynamical arguments, but they are also the most costly to observe. The Rocky Worlds DDT, which was selected as a result of community input to the Working Group on Strategic Exoplanet Initiatives with HST and JWST \citep{Redfield2024}, is including cooler, longer-orbit targets, with the understanding that these worlds require ``high-risk, high-reward'' observations. 

So far, substantial atmospheres have not been definitively detected on M dwarf rocky planets. However, many findings only rule out \ch{CO2}-bearing atmospheres (because the MIRI 15-$\mu$m filter that has become a workhorse for rocky planet observations is primarily sensitive to detecting \ch{CO2}) or thicker atmospheres down to
$\sim$1 bar of surface pressure, and may still allow tenuous atmospheres or those without significant \ch{CO2}. It is also possible that we are gathering a sample of airless rocky bodies, in which case we can begin to ask questions about their surface compositions and histories \citep{Kreidberg2019}. Trends in surface brightness temperature as a function of irradiation may actually be revealing a dependence on surface composition or degree of surface weathering \citep{Coy2025}.

One tantalizing turn-over in the airless rocky body trend comes when probing so-called ``lava worlds,'' or planets with equilibrium temperatures greater than $\sim$1000 K and usually orbiting FGK-type stars. Recent work suggests that when a permanent magma ocean is present, atmospheres can be retained, possibly composed of vaporized silicate material \citep{Zieba2022, Hu2024, Monaghan2025, Teske2025} and/or volatiles \citep{Maurice2024, Zilinskas2025, Nguyen2026}. These worlds represent an important link in planet formation and later atmospheric outgassing. 

\subsubsection{Additional strategies}

A promising avenue forward is to combine transmission and emission studies, as these techniques are orthogonal and sensitive to different atmosphere types. Emission is inherently sensitive to higher pressures, where heat is recirculated efficiently, whereas thin low pressure atmospheres may be indistinguishable from a bare rock in emission but are still detectable in transmission. Likewise, emission is also more sensitive to higher mean molecular weight atmospheres (more ``compact" with smaller scale heights), whereas transmission becomes more sensitive with lower mean molecular weight. \cite{Bennett2025} recently demonstrated the utility of combining approaches by showing that more parameter space (in terms of possible atmospheric pressure and mean molecular weight) can be ruled out when combining transmission and emission, thus providing more robust upper limits on any atmospheres that may be present under the noise. This will be an incredibly useful strategy in light of the complementarity of the upcoming DDT program and the \textit{JWST} Cycle 4 GO Program 7073, which have several overlapping targets. The former utilizes $\rm 15\;\mu m$ emission photometry with \textit{JWST}/MIRI, while the latter utilizes $\rm 1-5\;\mu m$ transmission spectroscopy with \textit{JWST}/NIRISS and \textit{JWST}/NIRSpec. Still, more work needs to be done to fully assess how these two approaches should be combined. Other approaches include measuring a planet's phase curve (e.g., \citealt{Luque2025, Gillon2025}), the amplitude of which also provides information about heat redistribution from the day to night, where a muted phase curve indicates meaningful recirculation, as well as using ``color phase curves,'' or a ratio of phase curves in two different bandpasses \citep{Deming2026}. 

Generally, we should tailor the observing strategy to a given planet/system based on its properties. In other words, not all good transmission targets are feasible for emission and vice versa. The biggest ongoing challenge will continue to be assessing the stellar variability and XUV environment, as this will dictate not only whether an atmosphere is present, but whether we can detect it. All efforts should continue to bridge the gap between exoplanet science and M dwarf astrophysics, while doing well to remember that not all M dwarfs are made equal. The smallest M dwarfs are fully convective, and the planets orbiting these stars likely experience much more volatile XUV environments compared to their cousins orbiting larger M dwarfs.

In addition to astrophysical challenges, it is worth noting that we also face significant technical challenges in observing rocky planet atmospheres with \textit{JWST}, as our most optimal targets (e.g., LTT~1445A~b, GJ~486~b) are often very bright and push up against the saturation limit of \textit{JWST}'s near infrared instruments. Future observations with the Extremely Large Telescope may be able to detect $\rm O_2$/$\rm O_3$ on M dwarf rocky exoplanets via cross-correlation \citep{Snellen2013, Rodler2014}, although they may also face their own technical challenges \citep[e.g.,][]{HardegreeUllman2023}. Additionally, an ongoing discussion should be whether a deep vs. broad approach (in terms of number of planets targeted) is more scientifically rewarding. In the future, significant detections \textit{or} robust nondetections will allow us to utilize observational data to refine our models in assessing whether atmospheric replenishment can overcome escape for M dwarf rocky planets.

\subsection{Sub-Neptune Worlds}\label{sec:subneptunes}

Sub-Neptunes are small gas-enveloped planets, as inferred from their low densities inconsistent with pure-rock compositions. Larger than the Earth but smaller than Neptune, they have a large demographic presence among the census of close-in planets \citep{Fulton2017}, while having no solar system equivalent to set a prior on their compositions (see \citealp{bean_nature_2021,kempton_transiting_2024} and refs. therein). The bulk makeup of sub-Neptunes is therefore interesting in its own right: being among the most common outcomes of planet formation, they can reveal the diversity of planetary building blocks across birth environments \citep{owen_murrayclay_2018,burn_water-rich_2024,parc_super-earths_2024,venturini_fading_2024}. Moreover, atmospheric mass-loss is believed to critically shape the sub-Neptune population, with planets at the lowest-mass end of the demographic being stripped of their envelopes over time \citep{Owen2016,Owen2017,gupta_sculpting_2019}.

Unlike small rocky-density planets, or larger gas giants, mass and radius measurements alone cannot distinguish whether sub-Neptunes are predominantly rocky (with a few percent hydrogen by mass), icy (with deep hydrospheres making up tens of percent of their mass), or host atmospheres otherwise enriched with heavy molecules by interior outgassing (e.g. \citealp{rogers_framework_2010,lopez_understanding_2014,aguichine_mass-radius_2021,rogers_conclusive_2023,nicholls_volatile-rich_2025}). This fundamental uncertainty is a key motivation for the study of sub-Neptune atmospheres and outflows, which can break this degeneracy by constraining the atmospheric mean molecular weight (e.g. \citealp{benneke_how_2013}). Once the envelope composition is constrained from retrievals or forward modeling, better estimates can be made of their core mass fraction and surface temperature-pressure conditions (e.g. \citealp{rogers_unveiling_2021,benneke_jwst_2024,nixon_new_2024}). Both of which are key metrics to distinguish between competing theories for sub-Neptune formation and evolution at the population level, as well as their potential habitability (\citealp{madhusudhan_habitability_2021}, but see \citealp{innes_runaway_2023,wogan_jwst_2024,schmidt_comprehensive_2025}).

Further, sub-Neptunes sit at a critical nexus in parameter space where their compositional evolution is shaped by the same key physical-chemical processes that underpin atmospheric escape and retention on small rocky worlds. Therefore, sub-Neptune science is a true stepping stone in terms of informing our tests of the ``cosmic shoreline'' hypothesis. Just like their smaller cousins, sub-Neptunes are believed to start out with molten interiors that gradually solidify (see \citealp{calder_most_2025}); they experience mass-loss with potential fractionation and substantial metal cooling \citep{2025Broome, kubyshkina_upper_2026, valatsou_oxygen_2026} modulated by their broad range of bulk metallicities and elemental enrichments inherited from formation \citep{burn_radius_2024, seo_2024}, surface outgassing \citep{arora_thin_2025}, chemical equilibration between their atmospheres and molten mantles \citep{schlichting_chemical_2022}, as well as overall volatile partitioning \citep{tejada_arevalo_sub-neptune_2025, piauletghorayeb2026windowwaterhydrogendemixingwarm}. However, while the small scale heights of rocky planet atmospheres have so far eluded chemical characterization, the precision level reached with \textit{JWST} transmission observations of exoplanetary terminator zones allows for detailed study of the imprints of these crucial processes on sub-Neptune envelopes (e.g. \citealp{nixon_magma_2025}).

\subsubsection{Sub-Neptune Atmospheres with JWST}

\textit{JWST} transmission spectroscopy has been successful in identifying a handful of molecules in warm and temperate sub-Neptune atmospheres (e.g. \citealp{madhusudhan_carbon-bearing_2023, benneke_jwst_2024, holmberg_possible_2024, piaulet-ghorayeb_jwstniriss_2024, luque_insufficient_2025, rigby_jwst_2025}). However, the lack of large-amplitude spectral features has left numerous \textit{JWST} sub-Neptune transmission spectra without means for meaningful compositional interpretation \citep{wallack_jwst_2024, ahrer_escaping_2025, teske_jwst_2025, gordon_jwst_2026, meech_jwst_2026, wallack_jwst_2026}. Namely, both hydrogen-rich envelopes with large scale heights but high-altitude aerosols, and high-metallicity atmospheres with small scale heights even when cloud-free \citep{benneke_how_2013} can explain most low-S/N spectra. Atmospheric escape therefore provides a much-needed complementary tool to constrain the bulk envelope compositions on sub-Neptunes, circumventing this degeneracy. Firstly, for the smallest sub-Neptunes, the correspondingly low inferred gas mass fractions for ``gas dwarf'' hydrogen-rich compositions can prove unstable against atmospheric escape estimates, providing a first Occam's razor argument in favor of atmospheric metal enrichment (see \citealp{piaulet_evidence_2023}). Secondly, observations of escaping material can further constrain the range of plausible lower-atmosphere compositions. 

\subsubsection{Sub-Neptune Outflows from Space \& the Ground}

Intermediate-sized sub-Neptunes present themselves as the best targets for probing atmospheric escape in exoplanets. Jupiter-sized planets are too massive to lose a significant portion of their primordial atmospheres throughout their evolution \citep[e.g.,][]{Lecavelier07}, while small Earth-sized planets may shed their volatile-rich atmospheres too quickly \citep[e.g.,][]{Owen2017}. Observations of outflows and atmospheric escape in sub-Neptunes have been conducted most successfully from ground-based facilities, providing detections of helium escape via the metastable He triplet. For instance, Keck II/NIRSPEC observations of the sub-Neptune TOI-836\,c revealed strong (0.7\%) excess He absorption \citep{Zhang2025}, indicating that this planet has retained at least some of its primordial atmosphere. On the other hand, \textit{JWST} near-infrared transmission observations \citep{wallack_jwst_2024} of this planet revealed only a featureless spectrum consistent with a high-metallicity atmosphere or high-altitude clouds/hazes, demonstrating the efficacy of outflow observations in providing an additional lever on determining atmospheric compositions.      

Ly$\alpha$ observations have also provided interesting constraints on sub-Neptune atmospheric escape and composition. \textit{HST}/STIS revealed ongoing loss of hydrogen in the multiplanet TOI-776 system from both the larger sub-Neptune TOI-776\,c (2.02 $\pm$ 0.14 $\rm R_{\oplus}$), as well as from its super-Earth sibling TOI-776\,b (1.85 $\pm$ 0.13 $\rm R_{\oplus}$) \citep{Loyd2025}. The in-transit Ly$\alpha$ detected for these planets is compatible with hydrogen escape rates of 0.03–0.6\% and 0.1–0.9\% of the total mass per billion years of each planet. \citet{rogers_2026}, in subsequently developing a method to place upper-limit constraints on the mean molecular weights of the TOI-776\,b and -c atmospheres from these escape observations, again demonstrated the utility of atmospheric mass-loss rate measurements for characterizing sub-Neptunes. This new technique can further be applied to He escape observations, and be employed to break the degeneracy between high-altitude aerosols and high metallicities in causing a flattening of transmission spectra, as demonstrated for the featureless spectrum of TOI-776\,c \citep{teske_jwst_2025, rogers_2026}. As both planets in the TOI-776 system lie just above the radius valley and are of mature (1–4 Gyr) ages, the detection of H escape is especially intriguing. Indeed, with a prior on their upper-limit atmospheric mean molecular weights, these planets pose a compelling test case for investigating the evolution of the sub-Neptune and super-Earth populations, as well as the strong role of hydrogen escape in sculpting the close-in sub-Neptune demographic. 
 
Furthermore, \textit{JWST}'s NIRISS/SOSS instrument offers limited sensitivity to He escape with $R\sim600$ spectral coverage of the 10833 \,\AA~He feature. \textit{JWST} has measured metastable He absorption during the transit of the 2$\rm R_{\oplus}$, 700\,K sub-Neptune GJ 3090\,b, which was later confirmed by high-resolution ground-based observations from Magellan II/WINERED. Compared to the NIRISS detection (1.0$\pm$0.2\%; 5$\sigma$), the WINERED transits indicate that the He signal is variable in amplitude and deeper than anticipated from SOSS alone \citep[2.033$\pm$0.086\%; 23.6$\sigma$ and  1.619$\pm$0.122\%; 13.3$\sigma$;][]{ahrer_escaping_2025,Vissapragada2026_GJ3090b}. Due to the low amplitude of the signal, this detection of He has strengthened the high-metallicity atmosphere hypothesis based on the planet's otherwise-ambiguous transmission spectrum. While similar in size, mass, and equilibrium temperature to GJ 3090\,b, He absorption was not detected for GJ 9827\,d with \textit{JWST} \citep{piaulet-ghorayeb_jwstniriss_2024}. In line with a ``steam world'' water-rich interpretation of its composition, potential super-solar H/He ratios in the atmosphere are further supported by planetary evolution modeling concerning the partitioning of total H and He between the atmosphere, mantle, and core \citep{gupta_fate_2025}. These observations of GJ 9827\,d motivated further modeling of H escape from water-rich envelopes, which indicated that even with significant H presence from high water abundances, and only partially suppressed escape from the high atmospheric metallicity, Ly$\alpha$ becomes a poor tracer of hydrogen escape given the larger ion fraction in the outflow \citep{piaulet-ghorayeb_jwstniriss_2024}. 

Looking forward, several avenues are available for exploring sub-Neptune atmospheres and outflows. Observations of atmospheric escape from both young and mature sub-Neptunes are critical to unraveling the evolution of outflows with time and composition. The intriguing detection of a He outflow from GJ 3090\,b \citep{ahrer_escaping_2025}, for example, demonstrates that mature exoplanets with enhanced metallicity can still show signs of atmospheric escape. Additionally, although there have been some non-detections of He \citep{Alam2024} in young sub-Neptunes due to probable depopulation of the metastable He line through confinement or magnetic field mechanisms, observations of other young targets have nonetheless revealed He \citep[e.g.,][]{Zhang2023} in line with predictions for atmospheric erosion occurring most strongly during the first hundreds of million years. Finally, NIRSpec/G140H -- with a grating more optimal than NIRISS/SOSS and NIRSpec/G140M for detecting outflows and sensitive to mass-loss rates that are two orders of magnitude lower than what is discernible from the ground \citep{DosSantos2023} -- provides improved means for observing atmospheric escape in sub-Neptunes, permitting greater insight into this diverse population.

\section{Conclusions and future outlook}\label{sec:conclusions}

In this workshop, we gathered with the objective of answering six science questions. We summarize our findings briefly here.

\paragraph{What observational strategies maximize information content about the physics of atmospheric escape?} The overall consensus on this topic is that we need to strive to observe multiple tracers of atmospheric escape and over multiple epochs corresponding to different phases of stellar activity cycles. This is an approach widely used for Mars studies and it should be adopted for exoplanets as well. The reason is because the chemical composition of upper atmospheres remains one of the most important sources of uncertainty when interpreting observations \citep{Zhang2025, taylor_2025, Taylor2026, GkouvelisPozuelos2026}. Another sticking point is the unknown EUV spectra of exoplanet host stars: this is a key ingredient in modeling and interpretation of observed escape signals \citep{dosSantos:2022}, so we will benefit from efforts to accurately determine the incident EUV irradiation on exoplanets that are known to be evaporating. As for survey design, the most pressing issue is obtaining an out-of-transit baseline flux that adequately measures the stellar spectra without any planetary absorption, if possible. The reason is because many planets may exhibit extended upper atmospheres whose absorption persists in time-series observations well outside of the optical transit \citep{allart_2025}. Finally, the scarcity of observations of photoevaporation in young exoplanets remains a major obstacle in inferring the early history of escape \citep[e.g.,][]{Gaidos2022, Feinstein2024, Alam2024}. Future dedicated campaigns on young transiting exoplanets will significantly advance our understanding of evolution of exoplanet atmospheres.

\paragraph{What observational strategies maximize information content about the presence and/or properties of secondary atmospheres?} The main takeaway from our discussions points to the direction of utilizing a multi-pronged approach that combines observations of transmission and emission spectra, as well as phase curves. Such an approach is costly, so it is more appropriate in dedicated follow-up programs to specific planets of interest for which there is evidence of a secondary atmosphere. Such dedicated campaigns should be preceded by wider surveys aiming to identify the presence of atmospheres \citep{Mansfield2019}. Critical to advancing these efforts is also a deep characterization of exoplanet host stars, particularly with contemporaneous measurements of their activity indexes and UV spectra \citep{France2016, Redfield2024}. Finally, there is a significant push to follow a knowledge ladder that first attempts to better understand atmospheres in sub-Neptunes first before moving forward to rocky planets. The development of novel experimental designs for observations of rocky planets \citep[e.g., the TRAPPIST-1~e/b program;][]{Allen2026} is a potential alternative to extract more information from existing data and technology.

\paragraph{What are the conditions necessary for outgassing a secondary atmosphere?} Volcanic activity and the availability of volatiles in the planetary interior are the main ingredients for outgassing a secondary atmosphere \citep{Kite.2020}. While the characterization of planetary surfaces through eclipse observations may provide tantalizing clues towards volcanic and tectonic activity \citep{Kreidberg2019,paragas:2025}, these are difficult to constrain observationally in exoplanets \citep{Gkouvelis2026AJ}, so the main avenue to answering this question is focused on modeling work. However, the discovery of potential outgassed atmospheres in ultra-short period rocky exoplanets \citep[e.g.,][]{Hu2024} has provided key observational constraints to help steer future theoretical developments related to this question. Whether these outgassed atmospheres can be retained over extended periods of time is the obvious follow-up question, particularly for planets orbiting M dwarfs.

\paragraph{Can rocky planets around M dwarfs retain detectable secondary atmospheres?} At the moment, it is still too early to establish a consensus on an answer to this question. On the theoretical modeling side, different studies have arrived at opposing conclusions, depending on their underlying assumptions and physics (e.g., the TRAPPIST-1 system). This implies a fundamental need for empirical constraints to inform and test such models. Yet on the observational side, campaigns with \emph{HST}, \emph{JWST} and ground-based facilities have yielded few conclusive results. Our most decisive observational results are atmospheric non-detections, implying mostly airless bodies, like LHS-3844 \citep{Kreidberg2019}, but only observationally-favorable targets have been thoroughly characterized, most of which are expected to be airless in the Cosmic Shoreline framework due to high irradiation. The most promising candidates for rocky planet atmospheres are actually coming from the hottest planets, which appear to be able to retain high-temperature rock vapor atmospheres \citep[e.g.,][]{Zieba2022}. Perhaps the most convincing observation of an atmosphere at lower temperatures is the recent detection of escaping He in LHS~1140b \citep{Cherubim2026}, a result that raises more questions than answers. At the moment, we are limited by our technologies, activity-induced stellar noise, and the observing time necessary to observe the most intriguing atmospheric targets. Observational campaigns like the Rocky Worlds DDT program are investing sizable effort towards answering this question. Characterization of larger sub-Neptune atmospheres can shed light on the questions of mass-loss and retention that are relevant in the rocky planet regime as well.

\paragraph{What is the role of atmospheric chemical makeup in regulating hydrodynamic escape?} The consensus on this question is that atmospheric composition has two main effects in regulating hydrodynamic escape: increasing the mean molecular weight tends to compress the atmosphere, making it less susceptible to escape, and the presence of metals affects radiative cooling rates, which tend to slow down thermal mass loss \citep{2025Broome}. Sub-Jovian planets seem to be the most affected planets when it comes to impacts of upper atmospheric composition. One key nuance is that recent modeling efforts have found that, at moderate metallicities, escape signals can actually be enhanced compared to pure H/He models due to an increase in electron density and He recombination, although their mass-loss rates are less affected \citep{taylor_2025}. Thus, taking into account the composition of upper atmospheres can change how we interpret observations, even for planets with H/He-dominated atmospheres. Much theoretical development still needs to be done to take into account the effect of molecular species in atmospheric escape simulations, which will be important for cooler planets. An important sticking point to modeling efforts is that some relevant astrophysical rates involving species heavier than H can be out of date \citep[e.g.,][]{SchulikOwen2025}, so future effort may benefit significantly from further developments in this topic. Finally, the negative feedback between efficient escape driving an increase in atmospheric metallicity \citep{Louca2025}, which in turn makes escape less efficient, deserves dedicated simulations in the future -- this is going to be crucial in better understanding the evolution of atmospheres in sub-Jovian worlds.

\paragraph{How can we accurately describe the physics that shape exospheres?} Extended upper atmospheres and exospheres are difficult to model without appealing to three-dimensional simulations since they depart from spherical symmetry above the planet's Roche lobe. Beyond this limit, interactions with the stellar wind, radiation and magnetic environment dominate the geometry of the upper atmosphere and in turn affects observable signatures \citep{Vidotto2025SPI}. Models that incorporate these physics have steadily been developed over the last few decades, but remain computationally expensive. State-of-the-art simulations have focused on understanding the impact of star-planet wind \citep{MacLeod2022} and magnetic interactions \citep{Presa2024} in observable signatures using (magneto-)hydrodynamic models for hot gas giants. The natural next steps for these simulations shall involve: (i) modeling of observed signals in sub-Jovian, cooler worlds, (ii) multi-fluid frameworks, and (iii) coupling with lower-atmosphere models. The latter is a difficult problem, but whether it is numerically tractable remains an open question.

\paragraph{Further open questions} Over the course of this workshop, several questions beyond those listed above were raised and warrant further investigation:

\begin{itemize}
    \item What do we need from the next-generation instruments in order to better understand atmospheric escape?
    \item How can we use exoplanet demographics to better understand atmospheric escape?
    \item How can we use escape observations to constrain stellar magnetic field strengths?
    \item What can we learn from comparative studies of planets within the same system or with other systems?
    \item How important are Jeans and non-thermal escape for the atmospheric evolution of rocky exoplanets?
\end{itemize}

In general, the field of atmospheric escape and retention is rich with open questions, compelling observations, and detailed models. Understanding which planets host atmospheres, as well as the evolution of those atmospheres, is of fundamental importance to determining the habitability of any planet. As we look towards the \textit{Habitable Worlds Observatory}, the open questions we pose here can be considered significant precursor science to fulfilling HWO's goal of identifying and quantifying biosignatures. Continued investment in the observations, modeling, laboratory measurements, and workforce behind questions of atmospheric escape and retention is necessary to fully reveal the origin and nature of worlds beyond our own.

\begin{acknowledgments}
We thank all the people that attended the STScI Fall Workshop 2025, ``Atmospheric Escape and Replenishment in Planetary Systems". We further acknowledge the crucial support of the Event Planning Group and Audio-Visual staff at the Space Telescope Science Institute. 
RDC thanks UKRI for their support via grant number UKRI1191 and the Alfred P. Sloan Foundation for funding under grant G-2025-25284 (AEThER).
YD was supported by the National Science and Technology Council of Taiwan (NSTC 115-2124-M-008-003, 115-2112-M-008-006, 114-2917-I-564-044, 114-2124-M-008-003, 114-2112-M-008-016), Taiwan Space Union (TSU), and by the Center for Star and Planet Formation at the Globe Institute, University of Copenhagen, Denmark.
LG acknowledges financial support from the Severo Ochoa grant CEX2021-001131-S funded by MCIN/AEI/10.13039/501100011033 and 
Ministerio de Ciencia e Innovación through the project PID2022-137241NB-C43.
CP-G acknowledges support from the E. Margaret Burbidge Prize Postdoctoral Fellowship from the Brinson Foundation, and from the Suzuki Postdoctoral Fellowship. 
KER was supported by NASA under award number 80GSFC24M0006.
MSc acknowledges STFC grant UKRI1195.
MZ acknowledges the Heising-Simons Foundation for funding 51 Pegasi b fellowship.
RA acknowledges the Swiss National Science Foundation (SNSF) support under the Post-Doc Mobility grant P500PT\_222212 and the support of the Institut Trottier de Recherche sur les Exoplan\`etes (IREx).
EG was supported by NASA awards 80NSSC20K0957 (Exoplanets Research Program) and 80NSSC21K0597 (Interdisciplinary Consortia for Astrobiology Research).
JK-T was supported by the Virtual Planetary Laboratory, a member of the NASA Nexus for Exoplanet System Science (NExSS), funded via the NASA Astrobiology Program grant no. 80NSSC23K1398, and by the Alfred P. Sloan Foundation under grant no. 2025-25204.
AL acknowledges funding from the European Union’s Horizon Europe research and innovation programme under grant agreement No. 101079231 (EXOHOST) and from UK Research and Innovation (UKRI) under the UK government’s Horizon Europe funding guarantee (grant number 10051045).
EKP is supported by a Juan Carlos Torres Postdoctoral Fellowship at the Massachusetts Institute of Technology.
AAV acknowledges funding from the Dutch Research Council (NWO), with project number VI.C.232.041 of the Talent Programme Vici.
CC was supported by NASA through the NASA Hubble Fellowship grant HST-HF2-51601.001-A, awarded by the Space Telescope Science Institute, which is operated by the Association of Universities for Research in Astronomy, Inc., for NASA, under contract NAS5-26555.
RF acknowledges support through NASA ICAR grant no. 80NSSC23K1358.
MTG acknowledges support through NSF Graduate Research Fellowship (DGE-2140004).
FL acknowledges support co-funded by the European Union (ERC-CoG, EVAPORATOR, Grant agreement No. 101170037). Views and opinions expressed are however those of the author(s) only and do not necessarily reflect those of the European Union or the European Research Council. Neither the European Union nor the granting authority can be held responsible for them.

\end{acknowledgments}

\begin{contribution}

LADS and JDL conceptualized and chaired the workshop, and led the writing of this manuscript. MKA, KAB, MIB, RDC, YC, YD, AE, KF, LG, XJ, CP-G, KER, ES, MSc and MD made significant contributions to the writing of this manuscript. RA, GB, VAB, HD-L, AD, MF, EG, JK-T, SSL, AL, PMC, GM, JO-M, EKP, LMRR, MSa, LS, RSS, JJS, TBT, AAV, SV and MWM made contributions to the writing and editing of this manuscript. AC, CC, AF, RF, MTG, KH, GK, FL, MCHL, AM and BKN reviewed the manuscript and provided significant feedback. All authors have read the manuscript and agree with its contents.

\end{contribution}

\bibliography{references}{}
\bibliographystyle{aasjournalv7}

\end{CJK*}
\end{document}